\documentclass[a4paper,UKenglish,cleveref,autoref,thm-restate,numberwithinsect,nolineno]{socg-lipics-v2021}
\hideLIPIcs  

\usepackage{mathtools}
\usepackage{booktabs}
\usepackage{tikz}
\usetikzlibrary{arrows.meta,positioning,calc,decorations.pathreplacing,patterns,shapes.misc,fit}

\newtheorem{fact}[theorem]{Fact}
\crefname{fact}{Fact}{Facts}

\newcommand{\R}{\mathbb{R}}
\newcommand{\Ot}{\widetilde{O}}
\newcommand{\Os}{O^{*}}
\newcommand{\ecc}{\operatorname{ecc}}
\newcommand{\diam}{\operatorname{diam}}
\newcommand{\Apo}{\operatorname{Apo}}
\newcommand{\Nb}[2]{N^{#1}[#2]}            
\newcommand{\Sh}[2]{\Lambda^{#1}[#2]}      
\newcommand{\II}{\mathcal{I}}           
\newcommand{\Nsea}{\mathcal{I}_{\mathrm{search}}}
\newcommand{\Lsea}{L_{\mathrm{search}}}

\definecolor{ca}{HTML}{0072B2}
\definecolor{cb}{HTML}{E69F00}
\definecolor{cc}{HTML}{009E73}
\definecolor{cs}{HTML}{8E44AD}
\definecolor{cg}{HTML}{999999}

\makeatletter
\@for\x:=theorem,lemma,corollary,proposition,definition,fact,remark\do{%
  \expandafter\def\csname theH\x\endcsname{\thesection.\arabic{theorem}}}
\makeatother

\AtBeginDocument{\hypersetup{pdfsubject={}}}

\title{Exact Diameter in Arbitrary Disk Graphs}
\titlerunning{Exact Diameter in Arbitrary Disk Graphs}

\author{Joachim Gudmundsson}{University of Sydney, Australia}{joachim.gudmundsson@sydney.edu.au}{https://orcid.org/0000-0002-6778-7990}{}
\author{Sampson Wong}{University of Copenhagen, Denmark}{sawo@di.ku.dk}{https://orcid.org/0000-0003-3803-3804}{}
\authorrunning{J. Gudmundsson and S. Wong}
\Copyright{Joachim Gudmundsson and Sampson Wong}



\EventEditors{John Q. Open and Joan R. Access}
\EventNoEds{2}
\EventLongTitle{42nd Conference on Very Important Topics (CVIT 2016)}
\EventShortTitle{CVIT 2016}
\EventAcronym{CVIT}
\EventYear{2016}
\EventDate{December 24--27, 2016}
\EventLocation{Little Whinging, United Kingdom}
\EventLogo{}
\SeriesVolume{42}
\ArticleNo{23}

\begin{document}
\maketitle

\begin{abstract}
We give a Las Vegas algorithm that computes the diameter of the intersection graph of $n$ disks with arbitrary radii in $\Os(n^{2-1/24})$ expected time. The running time is truly subquadratic, which answers an open question of Chan, Chang, Gao, Kisfaludi-Bak, Le and Zheng (FOCS'25). Their framework reduces the diameter problem to interval-cover queries. For unit-disk graphs they answer these queries with a method that relies on all radii being equal. For arbitrary squares they answer them through rainbow queries, which ask whether a query object intersects an object of every colour. We answer rainbow queries for arbitrary disks by point location in a farthest-colour subdivision built from Apollonius diagrams.
\end{abstract}

\section{Introduction}
\label{sec:intro}

\begin{figure}[b]
\centering
\includegraphics[width=\textwidth]{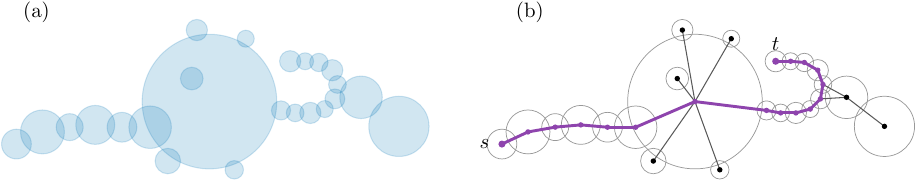}
\caption{(a) $24$ closed disks of arbitrary radii. (b) Their disk graph, with a vertex at each centre and an edge for each intersecting pair; the marked shortest path realises the diameter $\diam(G)=16$. }
\label{fig:setting}
\end{figure}

Given $n$ disks in the plane, their \emph{disk graph} (\cref{fig:setting}) has a vertex at each disk's centre and an edge between two vertices whose disks intersect. When all radii are equal it is called a \emph{unit-disk graph}. Disk graphs were introduced by Hale~\cite{Hale80} in 1980 to model interference in frequency assignment, where transmitters whose ranges overlap cannot share a channel. Disk graphs of arbitrary radii are among the most studied geometric intersection graphs, where disks of different radii can model transmitters of different power. For designing efficient algorithms, a disk graph may have $\Theta(n^2)$ edges, so it is desirable to use the geometric representation without listing the edges.

We consider connected, unweighted disk graphs, in which the length of a path is its number of edges. Let $d_G(u,v)$ denote the distance between vertices $u$ and $v$, that is, the number of edges on a shortest $u$--$v$ path. The \emph{eccentricity} $\ecc_G(u)=\max_v d_G(u,v)$ of a vertex $u$ is its distance to a farthest vertex, and the \emph{diameter} $\diam(G)=\max_u\ecc_G(u)$ is the largest distance in the graph $G$, see \cref{fig:setting}(b).

\begin{table}[t]
\centering
\begin{tabular}{@{}llll@{}}
\toprule
Objects & Diameter guarantee & Running time & Reference \\
\midrule
Unit disks            & Additive error 2  & $\Ot(n^{2-1/18})$ & \cite{CGL24} \\
Unit disks            & Additive error 1  & $\Ot(n^{2-1/18})$ & \cite{CGL24full} \\
Unit disks            & Exact             & $\Os(n^{2-1/18})$ & \cite{CCGKLZ25} \\
Arbitrary squares     & Exact             & $\Ot(n^{2-1/12})$ & \cite{CCGKLZ25} \\
Arbitrary pseudodisks & Additive error 2  & $\Ot(n^{2-1/14})$ & \cite{BJL26} \\
Arbitrary disks       & Exact             & $\Os(n^{2-1/24})$ & This paper \\
\bottomrule
\end{tabular}
\caption{Truly subquadratic diameter algorithms for planar intersection graphs (expected times). Throughout the paper, $\Ot$ hides polylogarithmic factors and $\Os$ hides $n^{o(1)}$ factors.}
\label{tab:results}
\end{table}

\subparagraph*{Diameter in general and structured graphs.}
Running breadth-first search (BFS) from every vertex computes all eccentricities in $O(mn)$ time on a graph with $n$ vertices and $m$ edges. The \emph{Orthogonal Vectors Hypothesis}~\cite{Wil05} asserts that deciding whether $n$ Boolean vectors of dimension $O(\log n)$ contain an orthogonal pair requires $n^{2-o(1)}$ time. Roditty and Vassilevska Williams~\cite{RV13} showed that under this hypothesis even distinguishing diameter~$2$ from diameter~$3$ in a sparse graph requires $n^{2-o(1)}$ time. Since the lower bound of~\cite{RV13} already holds for sparse graphs, sparsity alone does not help: an exact algorithm that is \emph{truly subquadratic}, running in $O(n^{2-\delta})$ time for a constant $\delta>0$, must exploit some other structure. For planar graphs, Cabello~\cite{Cab19} gave the first truly subquadratic algorithm, in $\Ot(n^{11/6})$ expected time, using abstract Voronoi diagrams. Ducoffe, Habib and Viennot~\cite{DHV22} introduced the distance VC-dimension of a graph, the VC-dimension of its family of balls, and used spanning paths of low stabbing number to obtain truly subquadratic algorithms for minor-free graphs and parameterised algorithms for graphs of bounded distance VC-dimension. Duraj, Konieczny and Pot\k{e}pa~\cite{DKP24} simplified the approach of~\cite{DHV22} and computed the diameter of a graph with diameter~$k$ and distance VC-dimension~$d$ in $\Ot(kmn^{1-1/d})$ time. For graphs of bounded distance VC-dimension, however, the algorithms of~\cite{DHV22,DKP24} are truly subquadratic only when the diameter is a small polynomial in~$n$~\cite{CCGKLZ25}.

\subparagraph*{Diameter of geometric intersection graphs.}
Disk graphs need not be sparse or planar. They do have bounded distance VC-dimension~\cite{CCGKLZ25}, but this alone leads to truly subquadratic algorithms only for small diameter. Bringmann, Kisfaludi-Bak, K\"unnemann, Nusser and Parsaeian~\cite{BKKNP22} initiated the fine-grained study of diameter in geometric intersection graphs. Under the Orthogonal Vectors Hypothesis, they ruled out truly subquadratic algorithms for unit balls in $\R^3$, unit segments and congruent equilateral triangles in the plane. These lower bounds do not cover disk graphs in $\R^2$, so whether their diameter can be computed in truly subquadratic time remained open, even for unit disks. Chang, Gao and Le~\cite{CGL24} computed the diameter of unit-disk graphs up to an additive error of~$2$ in $\Ot(n^{2-1/18})$ time, and reduced the error to~$1$ in the full version~\cite{CGL24full}. Chan, Chang, Gao, Kisfaludi-Bak, Le and Zheng~\cite{CCGKLZ25} settled the unit-disk case with an exact $\Os(n^{2-1/18})$ algorithm, which extends to disks with $n^{o(1)}$ distinct radii, and gave an $\Ot(n^{2-1/12})$ algorithm for squares of arbitrary sizes. The same authors have since studied many other objects in the plane~\cite{CCGKLZ26a} and in higher dimensions~\cite{CCGKLZ26b}. For arbitrary pseudodisks, de~Berg, Jansen and Lamme~\cite{BJL26} compute the diameter up to an additive error of~$2$ in $\Ot(n^{2-1/14})$ expected time. \Cref{tab:results} summarises these results. \Cref{app:related} discusses further related work. Both~\cite{CCGKLZ25} and~\cite{BJL26} ask whether the exact diameter of disk graphs with arbitrary radii can be computed in truly subquadratic time.

\enlargethispage{2\baselineskip} 
\subparagraph*{Our result.}
We give a positive answer to this question and present a truly subquadratic Las Vegas algorithm for computing the diameter of a disk graph with arbitrary radii.

\begin{theorem}[Exact diameter and eccentricities]
\label{thm:main}
Let $G$ be the connected unweighted intersection graph of $n$ closed planar
disks of arbitrary radii, given by their centres and radii. All vertex
eccentricities and the exact diameter of $G$ can be computed by a Las Vegas
algorithm in expected time $\Os\bigl(n^{2-1/24}\bigr)$.
\end{theorem}

\begin{figure}[t]
\centering
\includegraphics[width=\textwidth]{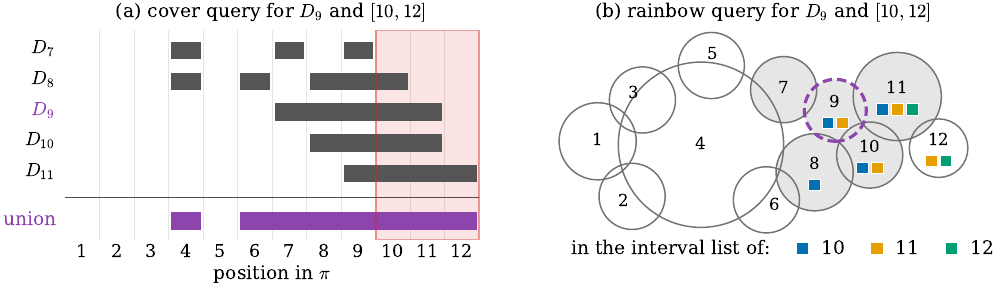}
\caption{Twelve disks, numbered by their positions in the vertex
ordering~$\pi$. (a) The interval lists of the neighbours of $D_9$, their union (purple) and a query interval (red). (b) The
rainbow query for $D_9$ and $[10,12]$ asks whether, for every colour, $D_9$
intersects a disk having that colour.}
\label{fig:framework}
\end{figure}

\subparagraph*{The framework of~\cite{CCGKLZ25}.}
The framework computes eccentricities by growing graph balls: the \emph{ball} of radius $r$ about a vertex consists of all vertices reachable from it in at most $r$ edges. Note that a vertex's eccentricity is the smallest radius at which its ball contains every vertex. Rather than storing each ball as a list of vertices, the framework chooses a fixed vertex ordering, called a \emph{stabbing path}, in which the balls used by the algorithm consist of few runs of consecutive vertices. Such an ordering exists because disk graphs have bounded distance VC-dimension~\cite{CCGKLZ25,DHV22}. Each ball is stored as an \emph{interval list}, a list of intervals of positions, so storage and processing costs depend on the number of intervals rather than on the number of vertices. The ball of radius $r+1$ about a vertex is the union of the balls of radius $r$ about the vertex's neighbours. To grow a ball, we therefore need to take the union of the neighbours' interval lists. To compute such unions quickly, the framework uses a data structure that answers \emph{cover queries}: given a query vertex and an interval, is the interval covered by the interval lists of the vertex's neighbours? For example, in \cref{fig:framework}(a), the cover query for $D_9$ and $[10,12]$ asks whether the red interval $[10,12]$ is covered by the purple union, which it is. The idea is to reduce cover queries to \emph{rainbow queries}, which ask whether, for every colour, a query object intersects an input object having that colour (\cref{sec:to-rainbow}). In \cref{fig:framework}(b), a disk is blue, orange or green if its interval list contains position $10$, $11$ or $12$, respectively, and a disk may receive several colours. The rainbow query asks whether, for every colour, $D_9$ intersects a disk having that colour. The framework of~\cite{CCGKLZ25} builds a data structure for rainbow queries on squares of arbitrary sizes.

Our algorithm extends this approach to disks of arbitrary radii using three ideas. First, we give a data structure for rainbow queries on disks of arbitrary radii. For a point~$q$, a \emph{farthest colour} is a colour whose nearest disk is farthest from~$q$. Our data structure divides the plane into regions with a common farthest colour (\cref{sec:rainbow}). Second, similar to~\cite[Section~5]{CCGKLZ25}, each vertex stores its \emph{shell} of radius~$r$, the vertices at distance exactly~$r$, instead of its ball. Our improvement over~\cite{CCGKLZ25} is that we give the vertices already reached to the data structure as an \emph{excluded set}, so that it does not report them (\cref{sec:growth}). Third, we construct a low-diameter decomposition for arbitrary disks, using the shortest-path algorithm of~\cite{BW25} (\cref{sec:framework-bb}).

\subsection{Concurrent work}
\label{sec:concurrent}

Independently of our work, Bae, Oh, Papadopoulou and Yoon~\cite{BOPY26} gave a diameter algorithm for arbitrary disk graphs with a better expected running time of $\Ot(n^{2-1/16})$. They also improve the running time for unit-disk graphs to $\Ot(n^{2-1/12})$, and construct exact distance oracles. Both our algorithm and theirs follow the framework of~\cite{CCGKLZ25} and answer rainbow queries using a farthest-colour subdivision. For $X$ disks in $g$ colours, \cite[Lemma~6]{BOPY26} extends the $\Ot(Xg)$ construction of Huttenlocher, Kedem and Sharir~\cite{HKS93} to arbitrary radii, whereas ours takes $\Ot(Xg^3)$ time. If we use their Lemma~6 instead, our algorithm matches their running time of $\Ot(n^{2-1/16})$.

\subsection{Overview}
\label{sec:overview}

\begin{figure}[b]
\centering
\includegraphics[width=0.8\textwidth]{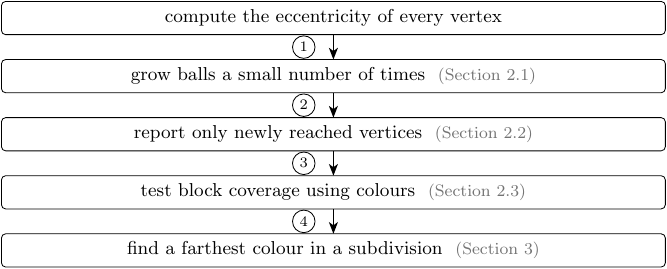}
\caption{The four links of the algorithm (\cref{sec:overview}).
Each task reduces to the one below it.}
\label{fig:chain}
\end{figure}

To compute the diameter we compute the eccentricity of every vertex and take the maximum. The algorithm reaches this goal through a chain of four \emph{links} (\cref{fig:chain}). Each link reduces the current task to a simpler one, and the last task is solved by a geometric data structure. Proofs omitted from the main text are given in the appendix.

\subparagraph*{Link 1: narrowing the search for each eccentricity.}
Growing every ball from radius~$0$ until it contains the whole graph would take too many growth steps. We therefore partition the vertices into pieces of diameter at most a parameter~$\Delta$, called a \emph{low-diameter decomposition}. Only $O(\frac{n}{\Delta}\log n)$ vertices are \emph{boundary vertices}, with a neighbour in another piece, and we run a breadth-first search from each of them. Within each piece, we choose an arbitrary reference vertex and run one additional BFS from it. Every vertex of the piece lies within distance~$\Delta$ of the reference vertex, so their eccentricities differ by at most~$\Delta$. The eccentricity of the reference vertex therefore identifies a range of $O(\Delta)$ radii in which the search from every other vertex of the piece must finish. We can also restrict attention to vertices sufficiently far from the reference vertex: this region contains every possible farthest vertex of every vertex in the piece. Every vertex in this region is also far from every vertex of the piece, so the restricted balls stay empty until the radius comes within $O(\Delta)$ of the eccentricity of the reference vertex. Growth can therefore start from an empty set at that point, and $O(\Delta)$ growth steps suffice. All pieces are processed together (\cref{sec:framework-bb}).

\subparagraph*{Link 2: reporting only newly reached vertices.}
A growth step needs only the vertices reached for the first time, that is, the next shell. As explained above, we obtain it from the current shells of the neighbouring vertices. The query itself excludes every vertex already reached, so the neighbours' interval lists are never combined into one long list (\cref{sec:growth}, \cref{fig:growth}). The excluded set marks the positions already reached. We search only the positions outside its intervals, using two questions about the neighbours' interval lists:
\begin{itemize}
\item An \emph{avoidance} query asks whether they cover none of a stretch, allowing us to skip it.
\item A \emph{cover} query asks whether they cover the whole stretch, allowing us to find where a run of newly reached vertices ends.
\end{itemize}

\subparagraph*{Link 3: testing coverage through colours.}
Avoidance queries reduce to intersection queries, which ask whether the query disk intersects any disk of a given set (\cref{sec:to-rainbow}). Cover queries reduce to rainbow queries as in \cref{fig:framework}(b), with one colour for each position of the query interval. To keep the number of colours small, we divide the vertex ordering into \emph{blocks} of $b$ consecutive positions, such as the block $[10,12]$ with $b=3$ in \cref{fig:framework}(b). A cover query on a long interval then needs one rainbow query for each block it contains (\cref{fig:blocks}). Within a block, a disk has the colours of the positions in its interval list. An interval that contains a whole block is handled by one intersection query per block instead, so a disk needs colours only in the blocks its intervals partially cover, at most two per interval.

\subparagraph*{Link 4: answering rainbow queries geometrically.}
A rainbow query reduces to finding a farthest colour of the query centre and testing whether the query disk reaches it. \Cref{sec:rainbow} constructs a planar subdivision identifying a farthest colour for each centre, using Apollonius diagrams of pairs and triples of colours (\cref{fig:farthest,fig:apollonius}). For $X$ disks in $g$ colours, it has complexity $O(Xg^2)$, is built in $\Ot(Xg^3)$ time, and answers queries in logarithmic time. Keeping the blocks short therefore makes the preprocessing affordable.

\subparagraph*{Running time.}
Two parameters control the running time: the piece diameter~$\Delta$ and the block size~$b$. The breadth-first searches from boundary vertices take $\Os(n^2/\Delta)$ time, and the queries on complete blocks take $\Os(n^2/b)$ time. In expectation, the stabbing path represents the balls of all growth steps with $\Os(\Delta n^{7/4})$ intervals, each giving at most $2b$ coloured disks, so by Link~4 the rainbow structures take $\Os(\Delta n^{7/4}b^4)$ time to build. Setting $\Delta=b=n^{1/24}$ balances the three terms, see \cref{sec:proof}.

\section{From eccentricities to rainbow queries}
\label{sec:framework}

\begin{figure}[t]
\centering
\includegraphics[width=\textwidth]{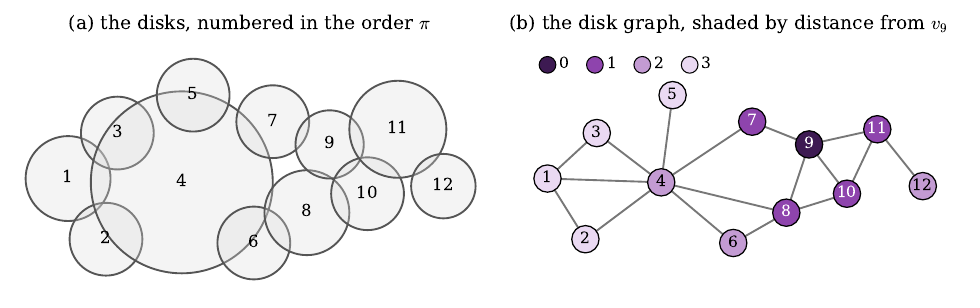}
\caption{The running example. (a) Twelve disks; $D_i$ is vertex $v_i$, at
position $i$ of $\pi$. (b) The disk graph, shaded by distance from $v_9$; $\diam(G)=5$ and
$\ecc_G(v_9)=3$.}
\label{fig:ex-graph}
\end{figure}

This section treats Links~1--3 and adapts the
framework of~\cite{CCGKLZ25}, following its terminology and notation where possible. The twelve disks of \cref{fig:framework} serve as a running example (\cref{fig:ex-graph}). Their ordering~$\pi$, from left to right, is chosen for illustration rather than by the algorithm.

\subsection{The eccentricity framework}
\label{sec:framework-bb}

Let $G$ be the disk graph of the $n$ input disks.
We identify each vertex $s\in V(G)$ with its disk $D_s$. For $s\in V(G)$ and
an integer $r\ge 0$ we define three subsets of $V(G)$: the \emph{closed
neighbourhood} $N[s]=\{t\in V(G):D_t\cap D_s\ne\emptyset\}$ of $s$, the
\emph{ball} $\Nb{r}{s}=\{t\in V(G):d_G(s,t)\le r\}$ of radius $r$ about $s$,
and the \emph{shell} $\Sh{r}{s}=\Nb{r}{s}\setminus\Nb{r-1}{s}$ of radius $r$,
the vertices at distance exactly $r$ from $s$, where $\Nb{r}{s}=\emptyset$ for $r<0$.
We use the following result for all breadth-first searches.

\begin{fact}[Shortest paths in disk graphs~\cite{BW25}]
\label{fact:sssp}
Single-source shortest paths in the unweighted intersection graph of $n$ disks can be computed in $O(n \log n)$ time without listing the edges.
\end{fact}

By applying \cref{fact:sssp} from every vertex, we obtain all eccentricities in
$O(n^2\log n)$ time. The framework of~\cite{CCGKLZ25} instead runs it only
from the few boundary vertices of a low-diameter decomposition, and handles all other vertices faster.

\begin{definition}[Low-diameter decomposition]
\label{def:ldd}
For a connected $n$-vertex graph $G$ and a scale $\Delta$, a
\emph{low-diameter decomposition} is a partition $P_1,\dots,P_k$ of $V(G)$
into sets, called \emph{pieces}, inducing connected subgraphs $G[P_1],\dots,G[P_k]$, such that
\[
  \diam(G[P_i])\le\Delta,\qquad
  |P_i|=\Omega(\Delta/\log n),\quad \text{and} \quad
  \sum_i |\partial P_i| = O(\frac{n}{\Delta} \log n),
\]
where $\partial P_i$ is the set of vertices of $P_i$ with a neighbour outside
$P_i$; its vertices are the \emph{boundary vertices} of $P_i$. The lower bound on $|P_i|$ ensures that there are only $O(\frac{n}{\Delta} \log n)$ pieces.
\end{definition}

The abstract decomposition of~\cite{CCGKLZ25} applies to arbitrary graphs, whereas its near-linear geometric implementation covers similar-sized pseudodisks and arbitrary squares. For arbitrary disks we use repeated shortest-path computations. This is slower, but fits within the $\Os(n^2/\Delta)$ bound that \cref{fact:framework} already spends on breadth-first searches from boundary vertices. \Cref{app:ldd} proves the following lemma; here we only describe the construction.

\begin{lemma}[Arbitrary-disk decomposition]
\label{lem:ldd}
For $n\ge2$ and $24\log n<\Delta\le n$, a low-diameter decomposition at scale $\Delta$ of a connected $n$-vertex disk graph can be built, together with its boundary sets, in $O(\frac{n^2}{\Delta}\log^2 n)$ time.
\end{lemma}

\begin{figure}[t]
\centering
\includegraphics{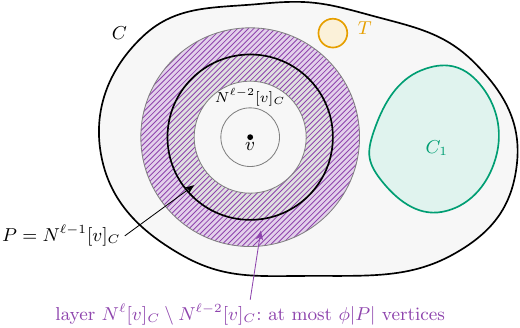}
\caption{One step of the decomposition (\cref{lem:ldd}) on a component $C$ (grey), with regions standing for sets of vertices. Circles bound balls about $v$ in $C$. The hatched ring is the two stopping layers, and the thick circle splits it at the boundary of the basic piece $P$. Of the components of $C\setminus P$, the algorithm recurses on $C_1$ (green) and attaches the small component $T$ (orange) to $P$.}
\label{fig:ldd}
\end{figure}

Let $\phi=\frac{24}{\Delta}\log n$. The construction repeatedly grows a ball
until its two outer layers are small (\cref{fig:ldd}). Starting from a vertex
$v$ of a remaining component $C$, it grows the ball about $v$ in $C$ and stops
at the first radius $\ell\ge2$ at which the \emph{stopping layers}, at
distances $\ell-1$ and $\ell$, together hold at most a $\phi$ fraction of the
ball of radius $\ell-2$. It removes the ball of radius $\ell-1$ as a
\emph{basic piece} and recurses on the components of the remainder. A
component with fewer than $1/\phi=\Delta/(24\log n)$ vertices is not split
further, but attached to the basic piece whose removal created it.

As in Link~1, each piece $P$ has a \emph{reference vertex} $s_P\in P$, whose eccentricity $e_P=\ecc_G(s_P)$ is known from a BFS. The eccentricity of every other vertex of $P$ lies in $[e_P-\Delta,\,e_P+\Delta]$, and a \emph{growth step} derives the sets of radius $r+1$ from those of radius $r$. We grow only the part of each ball inside a region far from $s_P$, through a window of $O(\Delta)$ radii:

\begin{definition}[Relevant region and modified balls]
\label{def:relevant}
The \emph{relevant region} of a piece $P$ is $R_P=\{t\in V(G): d_G(s_P,t)\ge e_P-2\Delta\}$, and for $s\in P$ the \emph{modified ball} and \emph{modified shell} are
$\Nb{r}{s}_P=\Nb{r}{s}\cap R_P$ and $\Sh{r}{s}_P=\Sh{r}{s}\cap R_P$; distances are still those of $G$.
The \emph{relevant radii} for $P$ are the integers $r$ with
$e_P-3\Delta\le r\le e_P+\Delta$.
\end{definition}

\begin{lemma}[The relevant region suffices]
\label{lem:relevant}
Let $P$ be a piece and $s\in P$. Then $|\ecc_G(s)-e_P|\le\Delta$, and every
vertex $t$ with $d_G(s,t)=\ecc_G(s)$ lies in $R_P$.
\end{lemma}

\begin{proof}
Since $\diam(G[P])\le\Delta$, we have $d_G(s,s_P)\le\Delta$, so $|\ecc_G(s)-e_P|\le\Delta$ by the triangle inequality. If $t$ is farthest from
$s$, then
$d_G(s_P,t)\ge d_G(s,t)-d_G(s,s_P)\ge\ecc_G(s)-\Delta\ge e_P-2\Delta$, so
$t\in R_P$.
\end{proof}

\begin{figure}[t]
\centering
\includegraphics[width=\textwidth]{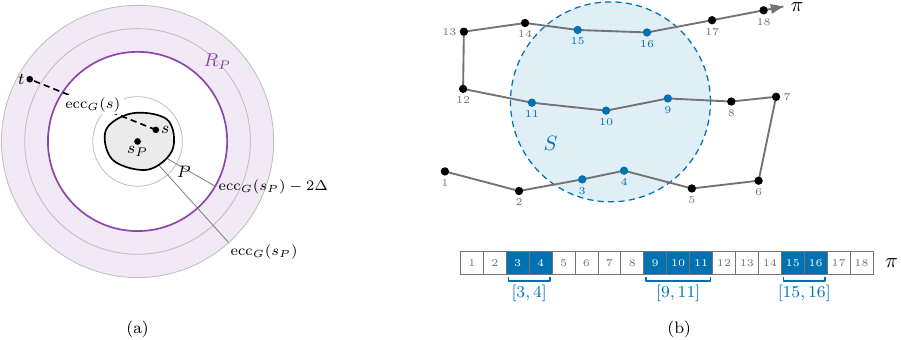}
\caption{(a) \Cref{lem:relevant}: circles are level sets of $d_G(s_P,\cdot)$; as
$d_G(s,s_P)\le\Delta$, a vertex $t$ farthest from $s$ lies in the shaded $R_P$.
(b) A stabbing path $\pi$. The set $S$
has the maximal intervals $[3,4]$, $[9,11]$ and $[15,16]$; its interval count,
three, is the number of times the path enters~$S$.}
\label{fig:relevant}
\end{figure}

Hence the eccentricity of $s\in P$ is
the least relevant radius $r$ with $\Nb{r}{s}_P=R_P$. \Cref{fig:relevant}(a) illustrates the lemma. The restriction also bounds the number of growth steps: every vertex of $R_P$ lies at distance at least $e_P-3\Delta$ from $s$, so the modified balls about $s$ are empty at all smaller radii. Growth can therefore start from the empty set at radius $e_P-3\Delta-1$, or from $\{s\}\cap R_P$ at radius~$0$ if $e_P-3\Delta-1<0$. At most $4\Delta+1$ growth steps then reach $e_P+\Delta$.

A \emph{stabbing path} is an ordering $\pi$ of $V(G)$, viewed as a path through the vertices. A set of vertices is
represented by its maximal intervals of consecutive positions in $\pi$; their
number is its \emph{interval count}, and the \emph{length} of an interval is
its number of positions (\cref{fig:relevant}(b)). The framework~\cite{CCGKLZ25} stores every
ball and shell in this way, in a stabbing path with small interval
counts. Each piece $P$ represents its sets in the restriction $\pi_P$ of $\pi$ to $R_P$: the vertices outside $R_P$ are deleted and the remaining positions are renumbered consecutively. Deleting positions cannot increase the number of intervals of a set, so a modified ball has at most as many intervals in $\pi_P$ as the corresponding ball has in $\pi$. A growth step then becomes the following problem on integer
intervals in $[1,u]$, the positions of $\pi$ or $\pi_P$, where $u=n$: each
disk $D_t$ stores the shell of radius $r$ about $t$, and the query for $s$
excludes the ball of radius $r$ about $s$, the vertices already reached, so
that only the shell of radius $r+1$ is reported (\cref{cor:growth-is}).

\begin{definition}[Interval searching with exclusions]
\label{def:is}
Every set below is a set of integer positions in $[1,u]$, given as the sorted
list of its maximal intervals. Each input disk $D$ \emph{stores} a set $I_D$.
A query consists of a disk $Q$ and a set $C_Q$, its \emph{excluded set},
whose intervals are the \emph{excluded intervals}. It asks for all positions
stored at input disks that intersect $Q$, except those in $C_Q$. More precisely, let $U_Q=\bigcup_{D\cap Q\ne\emptyset}I_D$ and $A_Q=U_Q\setminus C_Q$; the output is the sorted list of maximal intervals of $A_Q$.
\end{definition}

If the excluded sets are empty, this is ordinary interval searching. We measure the size of an
instance by two quantities: $\Nsea$ is the total number of input disks, queries, and input, excluded and output intervals, and $\Lsea$ is the total length of
the input and output intervals, lengths of excluded sets not counted. Every interval is
stored by its two endpoints. Thus $\Nsea$ measures the size of the
representations, excluded sets included, while $\Lsea$ counts only the positions of
input and output intervals: an excluded set is used only through its endpoints. For example, an input interval $[1,n]$ adds $1$ to $\Nsea$ and $n$ to $\Lsea$, whereas as an excluded set it adds only $1$ to $\Nsea$, so long excluded sets are cheap. Note that $\Lsea$ is the quantity $L_{IS}$ of~\cite{CCGKLZ25}, moreover, $\Nsea$ extends their $N_{IS}$, the number of input and output intervals, by also counting disks, queries and excluded intervals.

The framework of~\cite[Sections~3 and~5]{CCGKLZ25} runs a breadth-first search from every boundary vertex and computes the modified balls of all other vertices at the relevant radii by growth steps, propagating shells rather than balls~\cite[Section~5]{CCGKLZ25}. Because our queries report each new shell directly, the bounds on interval counts and lengths need new proofs, so we prove the following lemma, which states Link~1, in \cref{app:framework}.

\begin{lemma}[Link 1: eccentricity framework]
\label{fact:framework}
Let $G$ be a connected $n$-vertex disk graph with a low-diameter decomposition at scale $\Delta$. Computing all eccentricities of $G$ reduces, in $\Os(n^2/\Delta+\Delta n^{7/4})$ expected time, to $O(\Delta)$ instances of
interval searching with exclusions on disks of $G$, whose total sizes $\II=\sum\Nsea$ and $L=\sum\Lsea$ satisfy $E[\II]=\Os(\Delta n^{7/4})$ and $L\le2n^2$.
\end{lemma}

\subsection{Ball growth is interval searching with exclusions}
\label{sec:growth}

\Cref{lem:growth-step} expresses the ball and the shell of radius $r+1$ about
a vertex $s$ through those of radius $r$ about the vertices of $N[s]$, that
is, $s$ and its neighbours. Since $N[s]$ consists of the vertices whose disks
intersect $D_s$, this turns a growth step into a geometric query. We make this precise in
\cref{cor:growth-is}, which states Link~2.

\begin{lemma}[Growth step]
\label{lem:growth-step}
Let $G$ be a disk graph, $s$ a vertex, $r\ge0$ and $W\subseteq V(G)$.
Then
\begin{align*}
  \Nb{r+1}{s}\cap W&=\bigcup_{t\in N[s]}\bigl(\Nb{r}{t}\cap W\bigr),\quad\text{and}\\
  \Sh{r+1}{s}\cap W&=\Bigl(\bigcup_{t\in N[s]}\bigl(\Sh{r}{t}\cap W\bigr)\Bigr)\setminus\bigl(\Nb{r}{s}\cap W\bigr).
\end{align*}
\end{lemma}

\begin{corollary}[Link 2: a growth step is interval searching with exclusions]
\label{cor:growth-is}
Fix a vertex ordering $\pi$. For every piece
$P$, choose an integer $r_P\ge0$, and let each disk $D_t$ with $t\in P$ store
$\Sh{r_P}{t}_P$ as intervals of $\pi_P$, the restriction of $\pi$ to $R_P$. Then for every
non-boundary vertex $s$ of a piece $P$, the query with disk $D_s$ and excluded set
$\Nb{r_P}{s}_P$ reports exactly $\Sh{r_P+1}{s}_P$, and the queries of all pieces
form one instance of interval searching with exclusions.
\end{corollary}

The restriction to non-boundary vertices is essential: every disk intersecting
$D_s$ then belongs to $P$, so the query sees only shells of $P$, all in
the order $\pi_P$. For the same reason no query intersects an input disk of
another piece, so the pieces can share the universe $[1,n]$ and be solved
as one instance. Boundary vertices need no queries, since their distances
are known from the breadth-first searches.

\begin{figure}[t]
\centering
\includegraphics[width=\textwidth]{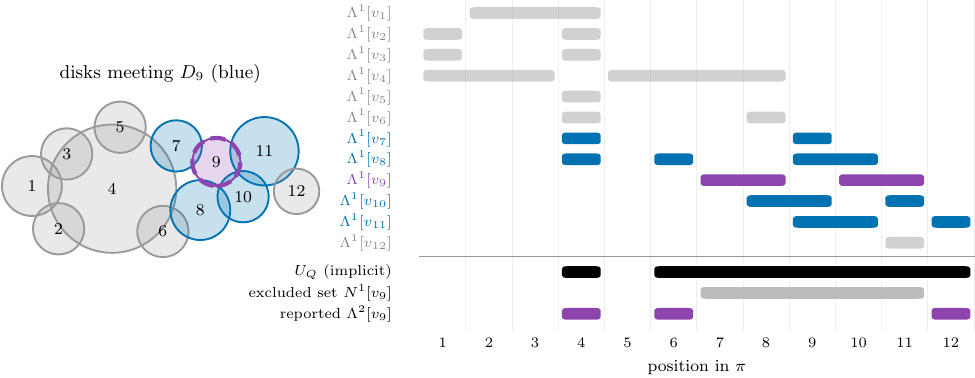}
\caption{One growth step in the running example, with $s=v_9$ and $r=1$.
Left: disks intersecting $D_9$ (dashed) are blue. Right: each $D_t$ stores
$\Sh{1}{v_t}$ as intervals of $\pi$; grey rows miss $D_9$.}
\label{fig:growth}
\end{figure}

\subparagraph*{Example.}
Consider $s=v_9$ and $r=1$ in the running example (\cref{fig:growth}). Every disk $D_t$ stores $\Sh{1}{v_t}$. For instance, $D_8$ stores the three intervals $[4]$, $[6]$ and $[9,10]$, because its neighbours $v_4,v_6,v_9,v_{10}$ are not consecutive in $\pi$. The query disk $D_9$ intersects $D_7,D_8,D_{10},D_{11}$ and itself, and the union of the intervals these five disks store is $U_Q=[4]\cup[6,12]$. With excluded set $\Nb{1}{v_9}=[7,11]$, the query reports $\{v_4,v_6,v_{12}\}=\Sh{2}{v_9}$. Position $5$ is absent from the answer because only $D_4$ stores $v_5$, and $D_4$ does not intersect $D_9$.

\subsection{From interval searching with exclusions to rainbow queries}
\label{sec:to-rainbow}

Link~3 reports $A_Q=U_Q\setminus C_Q$ by searching each gap of the excluded set
separately: it finds the next position of $U_Q$, and then the end of the maximal covered run within that gap. This is organised in
two layers. The first layer is
combinatorial: every query is answered using two kinds of queries about the union $U_Q$ of \cref{def:is}. A \emph{cover} query asks whether a query interval lies in $U_Q$, and an \emph{avoidance} query asks whether it is disjoint from $U_Q$ (\cref{fact:masked}). The second layer is geometric: both kinds of queries are answered with two data structures on disks. An \emph{intersection structure} for a set of disks answers \emph{intersection queries}, which ask whether a query disk intersects one of them, and a
\emph{rainbow structure} for a set of coloured disks decides whether a query
disk intersects a disk of every colour. Avoidance needs only intersection
structures. Cover also needs rainbow structures: the positions are split into
blocks, and the coverage of a block becomes a rainbow query
(\cref{lem:block-rainbow}).

\begin{lemma}[Interval searching with exclusions from cover and avoidance]
\label{fact:masked}
Suppose that cover and avoidance queries can be answered. Consider $q$
queries for interval searching with exclusions, with $M$ excluded intervals in
total. Let $K$ be the total number of output intervals and $L_{\mathrm{out}}$
their total length. These queries can be answered using:
\begin{itemize}
\item $O((q+M+K)\log u)$ avoidance queries;
\item $O(K\log u)$ cover queries, whose intervals have total length
  $O(L_{\mathrm{out}}\log u)$; and
\item $O((q+M+K)\log u)$ additional time.
\end{itemize}
\end{lemma}

Avoidance reduces to $O(\log^2 p)$ intersection queries on structures of
total size $\Ot(p)$, where $p\le\Nsea$ counts the input disks and their intervals (\cref{lem:avoid}). Cover is decided by partitioning the positions into \emph{blocks} of $b$
consecutive integers, the last block possibly shorter. A query interval is a union of complete blocks and at
most two partial \emph{endpoint blocks}. For an endpoint block we test the
requested positions one at a time, position $j$ by asking whether $Q$ intersects a disk whose
interval contains $j$. For a complete block $B$, an input
interval meeting $B$ either \emph{fully covers} $B$ or \emph{partially covers} it, and in the
latter case its interval contains an endpoint inside $B$, which can happen for
at most two blocks per input interval.

\begin{lemma}[Block coverage is a rainbow query]
\label{lem:block-rainbow}
Let $B$ be a block contained in a query interval, and let $Q$ be the query
disk. Assign a distinct colour to each position of $B$. For each input disk
$D$ and interval $I$ of $I_D$ that partially covers $B$, create a copy of
$D$ of the colour of $j$ for every $j\in I\cap B$. Then $B\subseteq U_Q$ if
and only if at least one of the following holds:
\begin{itemize}
\item $Q$ intersects an input disk $D$ having an interval in $I_D$ that
  contains all of $B$;
\item $Q$ intersects a coloured copy of every colour assigned to $B$.
\end{itemize}
\end{lemma}

The second alternative is a \emph{rainbow query}, answered in Link~4
(\cref{sec:rainbow}). A cover query on an interval $J$ therefore tests at most $2b$
positions in its endpoint blocks and meets $O(1+|J|/b)$ complete blocks.
Each complete block needs one intersection query and, if that fails, one
rainbow query, so the cover query uses $O(b+|J|/b)$ queries to the two
structures.

\subparagraph*{Example.}
For the query of \cref{fig:growth}, the excluded set $[7,11]$ leaves the gaps
$[1,6]$ and $[12,12]$. In $[1,6]$, avoidance finds position $4$, and the
cover test on $[4,5]$ fails, so the run is $[4]$. Continuing from $5$, we obtain
$[6]$, and from the gap $[12,12]$ we obtain $[12]$.

\begin{figure}[t]
\centering
\includegraphics[width=\textwidth]{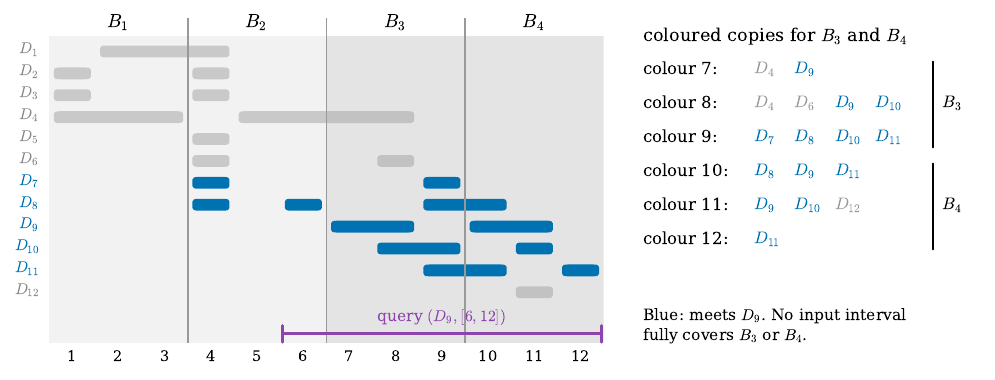}
\caption{The block reduction in the running example, for $D_9$ and $b=3$.
Left: the input intervals, blue for disks intersecting $D_9$; the query interval
$[6,12]$ is the endpoint position $6$ and the complete blocks $B_3$ and $B_4$.
Right: their coloured copies. Every colour has a blue copy, so $B_3$ and $B_4$
are covered. This query has no excluded set.}
\label{fig:blocks}
\end{figure}

To illustrate the block test,
consider the cover query $(D_9,[6,12])$ on $U_Q$ with $b=3$
(\cref{fig:blocks}). Position $6$ is covered by $D_8$, which intersects $D_9$, and
each colour of the complete blocks $B_3=[7,9]$ and $B_4=[10,12]$ has a copy
intersecting $D_9$, so the query is positive. Extending it to $[5,12]$ makes it
negative: position $5$ is stored only at $D_4$, which misses $D_9$.

By combining \cref{fact:masked,lem:block-rainbow} with the block and
avoidance structures of \cref{lem:online-cover,lem:avoid}, we obtain Link~3, whose
costs have two sources. An input interval of length $\ell$ contributes at most $2b$
coloured copies and fully covers at most $1+\ell/b$ blocks, so the block structures have total size $O(\Nsea b+\Lsea/b)$. By the bound above and
\cref{fact:masked}, the $O(K\log u)$ cover queries, of total length
$O(L_{\mathrm{out}}\log u)$, make $\Ot(Kb+L_{\mathrm{out}}/b)$ structure
queries, and the avoidance queries make $\Ot(\Nsea)$ more. In all these bounds, the term $\Nsea b$ accounts for coloured copies and endpoint blocks, and the term $\Lsea/b$ for complete blocks traversed by intervals.

\begin{lemma}[Link 3: interval searching with exclusions to rainbow queries]
\label{lem:link3}
Let $b\ge1$. An instance of interval searching with exclusions can be solved
using:
\begin{itemize}
\item intersection structures on sets of disks of total size
  $\Ot(\Nsea b+\Lsea/b)$;
\item for each block $B$, a rainbow structure on the set $X_B$ of coloured
  copies constructed in \cref{lem:block-rainbow}, with at most $b$ colours
  and $\sum_B|X_B|=O(\Nsea b)$.
\end{itemize}
The reduction makes $\Ot(\Nsea b+\Lsea/b)$ queries to these structures and
takes $\Ot(\Nsea b+\Lsea/b)$ additional time, not counting the time to build
and query the structures.
\end{lemma}

\section{Rainbow intersection with few colours}
\label{sec:rainbow}

This section provides Link~4, a data structure for rainbow queries on disks of arbitrary radii.

\begin{definition}[Rainbow query]
\label{def:rainbow}
Let $S$ be a set of $X$ disks, each with one of the colours $1,\dots,g$. A \emph{rainbow query} asks whether a closed disk $Q$ intersects a disk of every colour.
\end{definition}
Note that the same disk may appear several times with different colours; we call these appearances its \emph{copies}, as in \cref{lem:block-rainbow}, and each copy is a separate element of~$S$. We assume that every colour occurs, since otherwise every rainbow query is negative.

Let $S_c$ denote the disks of colour $c$ and let $n_c=|S_c|$, so that $\sum_c n_c=X$. For a disk $D_i$ with centre $p_i$ and radius $r_i$, its \emph{signed distance} from a point $q$ is $\delta_i(q)=\|q-p_i\|-r_i$, which is negative inside the disk. Throughout, \emph{nearest} refers to this distance. For a closed query disk $Q$ with centre $q$ and radius $R\ge0$,
\begin{equation}
\label{eq:intersect}
  Q\cap D_i\ne\emptyset
  \iff \|q-p_i\|\le R+r_i
  \iff \delta_i(q)\le R .
\end{equation}

\begin{definition}[Colour distance and farthest colour]
\label{def:colour-distance}
For a point $q$ let $f_c(q)=\min_{D_i\in S_c}\delta_i(q)$ and $F(q)=\max_{1\le c\le g}f_c(q)$. We call $f_c(q)$ the \emph{colour distance} of $c$. A colour attaining $F(q)$ is a \emph{farthest colour} at $q$. A \emph{farthest-colour subdivision} is a planar subdivision whose open faces are each labelled by a colour that is a farthest colour throughout the face.
\end{definition}
For equal radii, every $\delta_i$ is the distance to the centre minus a common constant, so the farthest-colour subdivision is the farthest-colour Voronoi diagram of the centres, which Huttenlocher, Kedem and Sharir~\cite{HKS93} showed to have complexity $\Ot(Xg)$ and to be computable in $\Ot(Xg)$ time.

By \eqref{eq:intersect}, $Q$ intersects a disk of colour $c$ if and only if $f_c(q)\le R$, so
\begin{equation}
\label{eq:rainbow-F}
  \text{the rainbow query with $Q$ is positive}\iff F(q)\le R .
\end{equation}

\begin{figure}[t]
\centering
\includegraphics[width=\textwidth]{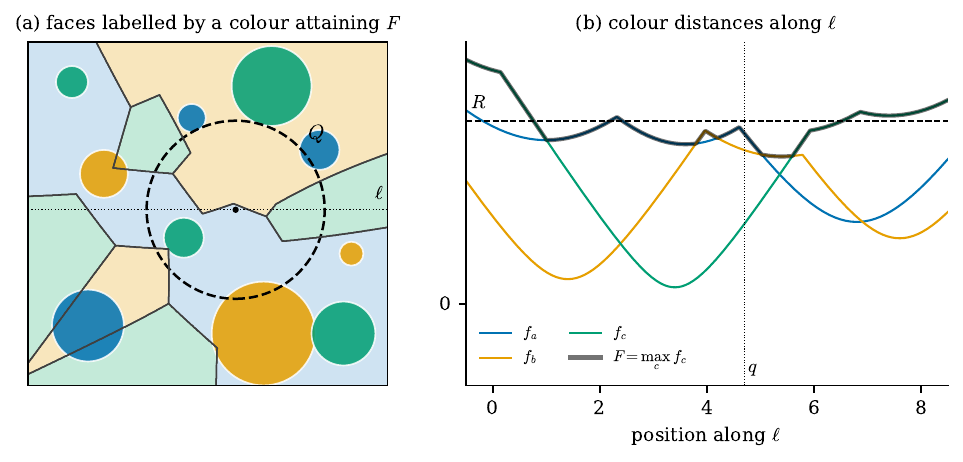}
\caption{The farthest-colour subdivision for ten disks in three colours.
(a) Faces show a colour attaining $F$. The dashed query disk $Q$
intersects a disk of every colour, as $F(q)\le R$. (b) The colour distances $f_a,f_b,f_c$
along the dotted line $\ell$ and their upper envelope $F$. Changes of the
farthest colour mark crossings of the subdivision; $F$ may also bend where
the nearest disk changes within a colour.}
\label{fig:farthest}
\end{figure}

We therefore build a farthest-colour subdivision rather than a representation of $F$ itself, and answer a query with two point locations. The first, in the subdivision, returns a farthest colour $c$ at $q$. The second, in the Apollonius diagram of $S_c$ (\cref{fact:apo}), returns a nearest disk $D_i$ of colour $c$, so $\delta_i(q)=F(q)$. A face therefore keeps its label when the nearest disk of its colour changes. \Cref{fig:farthest} shows the subdivision for ten disks and the functions along a line.

\begin{fact}[Nearest Apollonius diagrams~{\cite[Section~4]{For87}}]
\label{fact:apo}
For $m$ disks with centres $p_i$ and radii $r_i$, the nearest-disk subdivision
of the plane for the functions $\delta_i$, their \emph{Apollonius diagram}, has
complexity $O(m)$ and can be constructed in $O(m\log m)$ time and $O(m)$
space. After planar point-location preprocessing, a disk attaining
$\min_i\delta_i(q)$ at a query point $q$ can be found in $O(\log m)$ time. The
disks may overlap or contain one another.
\end{fact}

Fortune's formulation uses nonnegative additive weights. By adding the common
constant $M=\max_i r_i$ to all functions, we obtain the weights $M-r_i\ge0$ without changing the diagram, so \cref{fact:apo} applies to signed distances.
We denote by $\Apo(T)$ the diagram of a set $T$ of disks. We call $\Apo(S_c)$ the \emph{colour diagram} of $c$, $\Apo(S_a\cup S_b)$ the \emph{pair diagram} of $a,b$, and $\Apo(S_a\cup S_b\cup S_c)$ the \emph{triple diagram} of $a,b,c$.

\begin{definition}[General position]
\label{def:general}
A set of disks is in \emph{general position} if no two of them are internally tangent or equal, that is, $\|p_i-p_j\|\ne|r_i-r_j|$ for distinct disks $D_i,D_j$, and no point has equal signed distance to four of them.
\end{definition}
Three disks in general position have equal signed distance at finitely many points (\cref{lem:triple-finite}). Unfortunately, the block reduction violates this assumption, as it produces identical copies of one disk in different colours. \Cref{app:degenerate} removes this assumption by a symbolic perturbation.

The construction rests on three observations. First, the
boundary between two farthest colours $a$ and $b$ lies where $f_a=f_b$, and these
curves are read off the pair diagram of $a,b$
(\cref{sec:candidates}). Second, along such a curve the sign of $f_a-f_c$ for a third colour $c$ can change only where $f_a=f_b=f_c$, and these points are
read off the triple diagram of $a,b,c$
(\cref{sec:candidates}). Third, splitting the curves at these points leaves
arcs on which a single sample point decides whether the two tied colours
attain $F$ throughout the arc (\cref{sec:assemble}). The resulting
subdivision has complexity $O(Xg^2)$ and is built in $\Ot(Xg^3)$ time. We treat queries in \cref{sec:rainbow-queries} and arbitrary inputs in \cref{app:degenerate}.

\subsection{Equality graphs and triple points}
\label{sec:candidates}

For distinct colours $a,b$, let $E_{ab}=\{q: f_a(q)=f_b(q)\}$ be the
\emph{equality graph} of $a$ and $b$. The set $E_{ab}$ consists exactly of the bichromatic edges (edges between the region of a disk of colour $a$ and the region of a disk of colour $b$) of
the pair diagram $\Apo(S_a\cup S_b)$ together with their endpoints, since a point lies on such
an edge precisely when its nearest disks in $S_a\cup S_b$ include one of each
colour. It therefore has $O(n_a+n_b)$ vertices and edges. 

Along $E_{ab}$, the sign of $f_a-f_c$ for a third colour $c$ can change only where
$f_a=f_b=f_c$. We call such a point a \emph{triple point} of $a,b,c$, and  obtain these  points from the triple diagrams.

\begin{lemma}[Triple points]
\label{lem:triple}
In general position, a point $q$ is a triple point of distinct colours $a,b,c$, that is, $f_a(q)=f_b(q)=f_c(q)$, if and only if $q$ is a vertex of the triple diagram $\Apo(S_a\cup S_b\cup S_c)$
incident to regions of all three colours.
\end{lemma}

Each colour belongs to $g-1$ pairs and $\binom{g-1}{2}$ triples, so
\begin{equation}
\label{eq:counts}
  \sum_{\{a,b\}}(n_a+n_b) = (g-1)X
  \quad\text{and}\quad
  \sum_{\{a,b,c\}}(n_a+n_b+n_c) = \tbinom{g-1}{2}X.
\end{equation}

By \cref{fact:apo}, the equality graphs therefore have $O(Xg)$ vertices and edges in total, and there are $O(Xg^2)$ triple points; the triple sum is empty when $g<3$.

\subsection{Assembling the subdivision}
\label{sec:assemble}
\begin{definition}[Elementary arcs]
\label{def:equality}
An \emph{elementary arc} of $E_{ab}$ is an open arc obtained by splitting the
edges of $E_{ab}$ at their vertices and at the triple points on
$E_{ab}$.
\end{definition}

\begin{lemma}[One sample per arc]
\label{lem:arc-constant}
In general position, the condition $f_a=F$ holds either everywhere or
nowhere on the relative interior of an elementary arc $\gamma\subseteq E_{ab}$.
\end{lemma}

\begin{proof}
Fix a third colour $d$. A zero of $f_a-f_{d}$ in the relative interior of
$\gamma$ would be a point with $f_a=f_b=f_{d}$, which is a triple point, but $\gamma$ was split at every triple point. So
the continuous function $f_a-f_{d}$ has no zero on the relative interior of $\gamma$, which is
connected, and  its sign is constant there. As this holds for
every third colour $d$, the condition $f_a=F$ is constant
on $\gamma$.
\end{proof}

\begin{figure}[t]
\centering
\includegraphics[width=\textwidth]{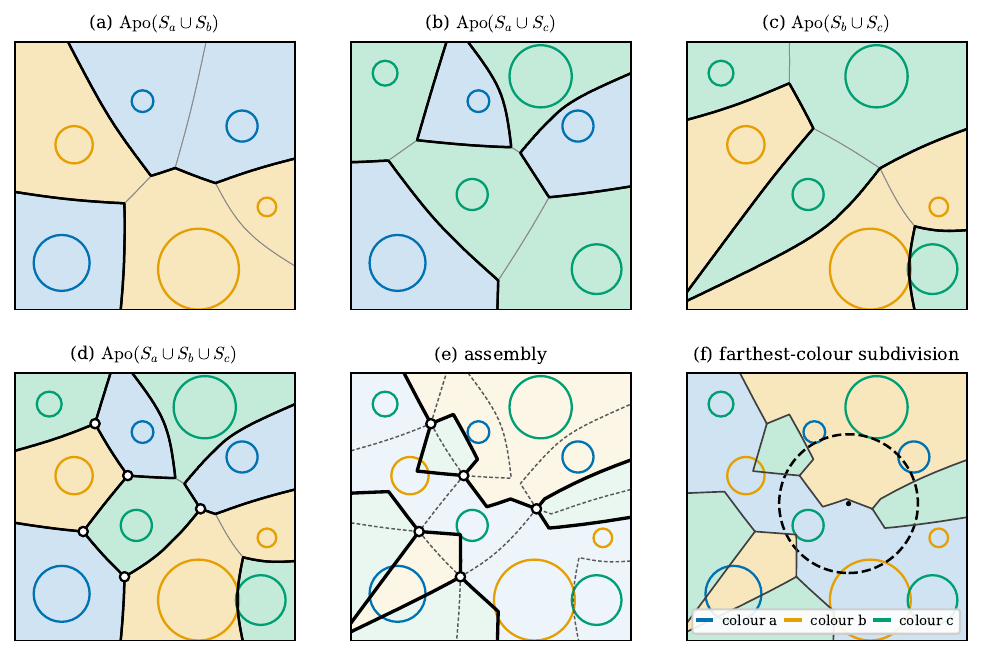}
\caption{Constructing the farthest-colour subdivision for the disks of
\cref{fig:farthest}. (a)--(c)~Pair
diagrams; thick edges separate colours and form $E_{ab}$, $E_{ac}$ and
$E_{bc}$, thin edges separate disks of one colour. (d)~The triple diagram;
the marked vertices are triple points (\cref{lem:triple}; a sixth lies outside
the window). (e)~Elementary arcs; solid arcs are kept in step~2, dashed
arcs are discarded. (f)~The kept arcs bound the faces of the farthest-colour
subdivision, with the query disk $Q$ of \cref{fig:farthest}.}
\label{fig:apollonius}
\end{figure}

Using \cref{lem:triple,lem:arc-constant}, we assemble the
subdivision in three steps, shown in \cref{fig:apollonius}. 
\begin{enumerate}
\item 
\emph{Splitting.} Build every pair and triple diagram, and read off the equality graphs and the triple points. Assign each triple point of $a,b,c$ to $E_{ab}$,
  $E_{ac}$ and $E_{bc}$, by point location in the corresponding pair diagram, and split the
  equality graphs there. By \eqref{eq:counts} we obtain
  $O(Xg^2)$ elementary arcs.
\item \emph{Selection.} Build every colour diagram with a point-location structure. For each elementary arc $\gamma\subseteq E_{ab}$, pick
  $q_\gamma$ in its relative interior (see \cref{app:degenerate} for an explicit choice) and keep $\gamma$ if $F(q_\gamma)=f_a(q_\gamma)$.
  Each $f_{d}(q_\gamma)$ is evaluated by point location in the colour diagram of $d$, so
  testing one arc costs $O(g\log X)$. \Cref{lem:arc-constant} shows
  that the outcome does not depend on the choice of~$q_\gamma$.
\item \emph{Assembly.} The kept arcs and their endpoints form a planar
  subdivision (\cref{lem:subdivision}), so the arrangement of all equality graphs is never built. Label each face using an incident kept arc $\gamma\subseteq E_{ab}$: on the side of $\gamma$ where $f_a>f_b$, the farthest colour is $a$, and on the other side it is $b$. If no arc is kept, one evaluation of $F$ labels the whole plane. Build a point-location structure.
\end{enumerate}

\begin{lemma}[Farthest-colour subdivision]
\label{lem:subdivision}
In general position, the elementary arcs kept in step~2 form the
edges of a farthest-colour subdivision. It has
complexity $O(Xg^2)$ and can be built, with a point-location structure, in
$\Ot(Xg^3)$ time.
\end{lemma}

\subsection{Queries}
\label{sec:rainbow-queries}

\begin{figure}[!b]
\centering
\includegraphics[width=\textwidth]{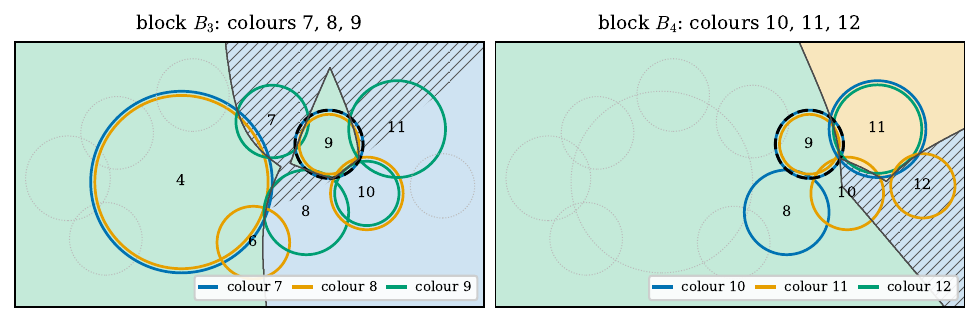}
\caption{Rainbow queries for the complete blocks $B_3$ and $B_4$ in the
running example. Each disk is outlined once for each of its copies in the
block, in the colour of that copy; dotted disks have no copy. Faces are shaded by a colour attaining $F$;
in hatched regions two colours tie because the same disk is nearest in both
(\cref{rem:coinciding}).}
\label{fig:ex-rainbow}
\end{figure}

\subparagraph*{Example.}
\Cref{fig:ex-rainbow} shows the farthest-colour subdivisions for the two
complete blocks $B_3$ and $B_4$ in the running example. The query disk is $D_9$ itself,
with centre $q$ and radius $R=r_9=0.90$. 
For $B_3$, the copies of $D_9$ give $f_7(q)=f_8(q)=\delta_9(q)=-0.90$, while $f_9(q)=0.56$. The first point location therefore returns colour $9$, since $q$ lies in a face labelled $9$. The second, in the colour diagram of $9$, returns $D_{11}$, and $\delta_{11}(q)=F(q)=0.56\le R$, so $D_9$ intersects a copy of colour $9$ and the query is positive. For $B_4$, the same two point locations return colour $12$ and again $D_{11}$, so that query is positive as well. Hence $B_3$ and $B_4$ are covered, as in \cref{fig:blocks}.

\subparagraph*{Arbitrary inputs.}
As \cref{fig:ex-rainbow} illustrates, copies of one disk in different colours can make two colours tie on a whole region, so the block reduction produces inputs that are not in general position. \Cref{app:degenerate} handles arbitrary inputs by a standard symbolic perturbation~\cite{EM90}, with the same bounds, and answers every query exactly, including at tangencies.

\begin{theorem}[Link 4: few-colour rainbow queries]
\label{thm:rainbow}
For a set of $X$ coloured disks with $g$ colours, in arbitrary position, a rainbow
structure can be constructed in $\Ot(Xg^3)$ time and $O(Xg^2)$ space. It
answers each rainbow query in $O(\log X)$ time.
\end{theorem}

\section{Putting it together}
\label{sec:proof}

We first instantiate the intersection and rainbow structures for disks, then combine the four
links, and finally choose the parameters. Proof of \cref{cor:grouped-search} is in \cref{app:proof}. 
\begin{corollary}[Interval searching with exclusions for disks]
\label{cor:grouped-search}
For an integer $b\ge1$, interval searching with exclusions for arbitrary disks can be
solved exactly in total time $\Ot\bigl(\Nsea b^4+\Lsea/b\bigr)$.
\end{corollary}

\begin{proposition}[Parameterised exact computation]
\label{prop:param}
Let $n\ge2$, and let $\Delta$ and $b$ be integers with $24\log n<\Delta\le n$ and
$1\le b\le n$. Then all eccentricities
of a connected disk graph with $n$ vertices can be computed exactly by a Las
Vegas algorithm in expected time
\begin{equation}
\label{eq:param}
  \Os\Bigl(\frac{n^2}{\Delta}+\Delta n^{7/4}b^4+\frac{n^2}{b}\Bigr).
\end{equation}
\end{proposition}

\begin{proof}
Construct the decomposition by \cref{lem:ldd}, within the first term. Run the
reduction of \cref{fact:framework} (Link~1), whose own cost,
$\Os(n^2/\Delta+\Delta n^{7/4})$, lies within the first two terms. Solve every instance of interval searching with exclusions (Link~2) by \cref{cor:grouped-search} (Links~3 and~4) with the same $b$.
If the
$j$th instance has size parameters $\II_j$ and $L_j$, the total time is
\[
  \sum_j\Ot\bigl(\II_jb^4+L_j/b\bigr)=\Ot\bigl(\II b^4+L/b\bigr),
\]
so the $O(\Delta)$ instances introduce no additional factor of $\Delta$. This bound is linear in
$\II$ and $L$, so by taking expectations and substituting
$E[\II]=\Os(\Delta n^{7/4})$ and $L\le2n^2$, we obtain
$\Os\bigl(\Delta n^{7/4}b^4+n^2/b\bigr)$.
By \cref{cor:grouped-search}, every instance is solved exactly, so \cref{fact:framework} yields the exact eccentricities. Randomisation occurs only in the
construction of the stabbing path, and the answers are correct for every order, so the algorithm is Las Vegas.
\end{proof}

\begin{proof}[Proof of \cref{thm:main}]
The terms $n^2/\Delta$ and $n^2/b$ of
\eqref{eq:param} impose the same lower bound on $\Delta$ and $b$, and
increasing either parameter enlarges the preprocessing term
$\Delta n^{7/4}b^4$, so we take $\Delta=b=n^{\varepsilon}$. The terms are then $n^{2-\varepsilon}$ and $n^{7/4+5\varepsilon}$, which balance at $\varepsilon=1/24$. We therefore set
$\Delta=b=\lceil n^{1/24}\rceil$, so that all three terms are $O(n^{47/24})$. For sufficiently large $n$ the scale satisfies
$\Delta>24\log n$, so by \cref{prop:param} all eccentricities are computed in
$\Os(n^{47/24})$ expected time, and the diameter is their maximum. For the
finitely many $n$ violating the scale condition, run the algorithm of
\cref{fact:sssp} from every vertex.
\end{proof}

More generally, a rainbow structure with $\Ot(Xg^{\alpha})$ preprocessing and polylogarithmic query time gives an $\Os(n^{2-1/(4(\alpha+3))})$ algorithm, so reducing~$\alpha$ improves the diameter exponent.


\bibliography{diameter}


\newpage

\appendix

\section{AI Statement}

The results were developed through interactions between the authors and LLMs (ChatGPT 6 and Claude 5.5). The paper was written by the authors with assistance from LLMs.

\section{Other related work}
\label{app:related}

\subparagraph*{Shortest paths in disk graphs.}
Breadth-first search (BFS) can be run on a disk graph without listing its edges. The search uses additively weighted nearest-neighbour queries to find the unvisited disks that intersect the current frontier. For unit-disk graphs, Roditty and Segal~\cite{RS07} used this approach and gave a BFS algorithm with expected running time $O(n \log^6 n)$, Cabello and Jej\v{c}i\v{c}~\cite{CJ15} improved the running time to $O(n\log n)$, and Chan and Skrepetos~\cite{CS16} showed that linear time suffices once the centres are presorted by both coordinates. 

For arbitrary disks, the dynamic additively weighted Voronoi diagrams, also called Apollonius diagrams, of Kaplan, Mulzer, Roditty, Seiferth and Sharir~\cite{KMRSS20} give a randomised near-linear time algorithm for BFS. Two independent recent papers, by de~Berg and Cabello~\cite{BC25} and by Brewer and Wang~\cite{BW25}, improve the running time to $O(n\log n)$, which is optimal. De~Berg, Jansen and Lamme~\cite{BJL26} extend the near-linear single-source shortest paths algorithm to every class of objects of near-linear union complexity, including pseudodisks.

Listing all pairwise distances explicitly takes quadratic time. For unit disks, Chan and Skrepetos~\cite{CS16} nevertheless computed an implicit representation of all shortest paths, and the diameter, in slightly subquadratic time $O(n^2\sqrt{\log\log n/\log n})$. Their representation supports constant-time distance queries and reports a shortest path in time proportional to its length. Their later reduction of all-pairs shortest paths to offline intersection detection solves the problem for arbitrary disks in $O(n^2\log n)$ time~\cite{CS19}.

The diameter, however, is a single number, which naturally raises the question whether it can be computed without computing all distances.

\subparagraph*{Diameter.}
The lower bound of Roditty and Vassilevska Williams~\cite{RV13} started a rich line of work on approximating the diameter~\cite{BRSVW18,CLRSTV14}. For graphs of treewidth $k$, Abboud, Vassilevska Williams and Wang~\cite{AVW16} computed the diameter in $2^{O(k\log k)}n^{1+o(1)}$ time, and showed that, under the Orthogonal Vectors Hypothesis, even a $(3/2-\delta)$-approximation in $2^{o(k)}n^{2-\varepsilon}$ time is impossible, so the exponential dependence on~$k$ cannot be avoided. For planar graphs, Gawrychowski, Kaplan, Mozes, Sharir and Weimann~\cite{GKMSW21} improved the algorithm of Cabello~\cite{Cab19} to deterministic $\Ot(n^{5/3})$ time with additively weighted Voronoi diagrams on planar graphs. Duraj, Konieczny and Pot\k{e}pa~\cite{DKP24} simplified the approach of~\cite{DHV22} and computed the diameter of a graph with diameter~$k$ and distance VC-dimension~$d$ in $\Ot(kmn^{1-1/d})$ time. Before the exact algorithm of~\cite{CCGKLZ25}, Chang, Gao and Le~\cite{CGL24} computed the diameter of unit-disk graphs up to an additive error of~$2$ in $\Ot(n^{2-1/18})$ time, and reduced the error to~$1$ in the full version~\cite{CGL24full}.

\section{Proofs for Section~\ref{sec:framework}}
\label{app:framework}

The framework does not propagate ordinary balls but the modified balls and shells of \cref{def:relevant}, with $\Nb{r}{s}_P=\Sh{r}{s}_P=\emptyset$ for $r<0$. Let $\rho_P=\max\{0,\,e_P-3\Delta-1\}$ and $\rho^*_P=e_P+\Delta$, so that every relevant radius $r\ge0$ satisfies $\rho_P\le r\le\rho^*_P$.

The modified sets use distances in $G$, not in the induced subgraph $G[R_P]$ since a shortest path from $s$ to a vertex of $R_P$ may leave $R_P$. The recurrences remain valid because restriction to a fixed set commutes with their unions and
differences. In each growth step, the sets of a piece $P$ are represented in the
restricted order $\pi_P=\pi|_{R_P}$. A non-boundary query disk of $P$ intersects
only disks of $P$, so local position labels can be reused between pieces when
a step is batched. Each query has the old ball as its excluded set and reports
only the new shell. The following proof accounts for these representations,
their construction, and every interval operation.

The proof uses the stabbing-path theorem of~\cite{CCGKLZ25} as a black box. The \emph{dual shatter dimension} of a set system $(X,\mathcal S)$ is the smallest $d$ such that any $k$ sets of $\mathcal S$ split $X$ into $O(k^d)$ classes of elements with equal membership, and $\mathrm{runs}_\pi(S)$ is the number of maximal intervals of $S$ in an ordering $\pi$ of $X$.
\begin{fact}[Stabbing paths~{\cite[Lemma~2.10]{CCGKLZ25}}]
\label{fact:stabbing}
Let $(X,\mathcal S)$ be a set system with $|X|\le n$ and $|\mathcal S|\le m$ whose dual shatter dimension is at most $d$, and suppose that the elements of any $S\in\mathcal S$ can be reported in $T_0(n)\ge n$ time. For every $1\le\rho\le m$, an ordering $\pi$ of $X$ with $\sum_{S\in\mathcal S}\mathrm{runs}_\pi(S)=\Ot(mn/\rho+m\rho^{d-1})$ can be computed in $\Ot(T_0(n)\rho)$ time, with high probability.
\end{fact}

\begin{proof}[Proof of \cref{fact:framework}]
We prove the reduction independently of its geometric implementation, assuming
that each searching instance returns the sets of \cref{def:is} exactly; the
implementation and its cost are given by \cref{cor:grouped-search}. We use
\cref{fact:sssp} and \cref{fact:stabbing}, applied to ordinary graph balls as below. If
$n=1$, the single eccentricity is zero; assume $n\ge2$.

\emph{Precomputation.}
Let $\mathcal P$ be the given partition and $B_\partial=\bigcup_{P\in\mathcal P}\partial P$; then $|\mathcal P|=O(\frac{n}{\Delta}\log n)$ by the lower bound on the sizes of the pieces, and $|B_\partial|=O(\frac{n}{\Delta}\log n)$. Compute and store all distances from every vertex of $B_\partial$ and from every reference vertex, and their eccentricities, in $\Ot(n^2/\Delta)$ time. For each piece, $e_P$ and $R_P$ are obtained by scanning the distance array of $s_P$, in $O(n|\mathcal P|)=\Ot(n^2/\Delta)$ time in total. Thus $h_P=\rho^*_P-\rho_P\le4\Delta+1$, each source's eccentricity is at most $\rho^*_P$, and every relevant region is nonempty.

\emph{One global order, restricted separately in each piece.}
Consider the indexed family of ordinary balls
\[
  \mathcal S=\bigl\{\Nb{r}{s}:P\in\mathcal P,\ s\in P,\
  r\in[\rho_P-1,\rho^*_P]\cap\mathbb Z\bigr\},
\]
including boundary sources, repeated ranges and the empty balls of radius $-1$.
The number $m$ of indices is $O(\Delta n)$. Repeated ranges do not increase the
dual shatter dimension, and they keep their multiplicities in the sum of
interval counts and in sampling. The source and radius of an indexed range are
obtained from prefix sums of the per-piece index counts, and its elements can
be reported in $O(n\log n)$ time by \cref{fact:sssp}. The bound on the
generalised distance VC-dimension of pseudodisk graphs~\cite[Theorem~2.9]{CCGKLZ25}
gives dual shatter dimension at most four for this family, by the implication
for graph balls used in~\cite[Lemma~5.1]{CCGKLZ25}. \Cref{fact:stabbing} with $X=V(G)$, $m=O(\Delta n)$, $d=4$, $T_0(n)=O(n\log n)$ and $\rho=\lceil n^{1/4}\rceil$, for which $mn/\rho+m\rho^{3}=O(\Delta n^{7/4})$, constructs, in $\Ot(n^{5/4})$ time, an order $\pi$ such that, with high probability,
\begin{equation}
\label{eq:H}
  H:=\sum_{(P,s,r)}\mathrm{runs}_\pi\bigl(\Nb{r}{s}\bigr)=\Os(\Delta n^{7/4}),
\end{equation}
where $\mathrm{runs}_\pi(S)$ is the number of maximal intervals of $S$ in $\pi$,
and the empty set has no runs. The family need not be listed as sets; the
indexing and the reporting oracle suffice.

For each piece, form $\pi_P=\pi|_{R_P}$ with local positions, in $O(n)$ time.
If $S$ is the union of $k$ intervals of $\pi$, each of them meets $R_P$ in an
interval of $\pi_P$ or not at all, so
\begin{equation}
\label{eq:restrict}
  \mathrm{runs}_{\pi_P}(S\cap R_P)\le\mathrm{runs}_\pi(S).
\end{equation}
This uses the restricted order on the left; intersecting in the unchanged order
need not preserve the bound. Let $H'$ be the sum of the interval counts of all
modified balls of the indexed family, each in its order $\pi_P$; then
$H'\le H$. For unions of intervals $A$ and $B$, removing one interval of $B$
increases the number of components by at most one, so
$\mathrm{runs}(A\setminus B)\le\mathrm{runs}(A)+\mathrm{runs}(B)$. Every
modified shell in the propagated range of radii is the difference of two
consecutive modified balls, so the interval counts of all modified shells sum to
at most $2H'$. This includes the initial shells, since balls of negative radius
are empty.

\emph{Initialisation and exact propagation.}
Initialise the non-boundary vertices: the ball
and shell of radius $\rho_P$ are empty if $\rho_P>0$, and equal to
$\{s\}\cap R_P$ otherwise. Indeed, if $\rho_P=e_P-3\Delta-1>0$ and
$s\in P$, then $d_G(s_P,s)\le\Delta$ because $\diam(G[P])\le\Delta$, so every
$t$ with $d_G(s,t)\le\rho_P$ satisfies
$d_G(s_P,t)\le e_P-2\Delta-1$ and hence $t\notin R_P$; if $\rho_P=0$,
the sets of radius $0$ are $\Nb{0}{s}\cap R_P=\Sh{0}{s}\cap R_P=\{s\}\cap R_P$
by definition. For each boundary source $t\in P$, scan $\pi_P$ once
and, using the stored distances, append each position to the list for its
distance, coalescing consecutive positions with the same distance. This builds
all shell lists of $t$ in $O(n)$ time, not $O(n)$ per radius; lists for
distances outside the propagated range are discarded. All these scans take
$\Ot(n^2/\Delta)$ time.

In step $j=0,\dots,\max_P h_P-1$, every piece $P$ with $r=\rho_P+j<\rho^*_P$
is active. Each disk $D_t$ with $t\in P$ stores the intervals of
$\Sh{r}{t}_P$, and for each $s\in P\setminus\partial P$ we submit the query
with disk $D_s$ and excluded set $C_s=\Nb{r}{s}_P$. Every disk intersecting $D_s$ belongs to
$P$, because $s$ is not a boundary vertex, so by \cref{lem:growth-step} with
$W=R_P$ the query returns
\[
  \Bigl(\bigcup_{t\in N[s]}\Sh{r}{t}_P\Bigr)\setminus\Nb{r}{s}_P=\Sh{r+1}{s}_P;
\]
the self-term $t=s$ lies in the excluded set and causes no error. Merging the output
with $\Nb{r}{s}_P$ gives $\Nb{r+1}{s}_P$. Correctness follows by induction on
the steps, using the stored distances for the boundary sources. The same
universe $[1,n]$ serves all pieces in a step: local labels of different pieces
may coincide, but no query intersects an input disk of another piece. Hence the
pieces of a step form a single instance, finished pieces contribute no
records, and there are $O(\Delta)$ steps.

The cardinality of each ball is maintained by adding the lengths of its new
shell, which is disjoint from the old ball. By \cref{lem:relevant}, the
eccentricity of a source is the first radius, including the initial one, at
which this cardinality equals $|R_P|$. Boundary eccentricities are already known, so all
eccentricities are found by the last step.

\emph{Interval counts, lengths and bookkeeping.}
Each shell representation is used at most once as an input and at most once as
an output, contributing at most $2H'$ each. The excluded sets form a subfamily of the
indexed modified balls and contribute at most $H'$. There are $O(\Delta n)$
input-disk and query records, including those with empty lists or empty
answers. Consequently
\begin{equation}
\label{eq:Nbound}
  \II\le5H'+O(\Delta n)\le5H+O(\Delta n).
\end{equation}
For each source, the modified shells at distinct radii are disjoint, so the
input lengths sum to at most $n^2$, as do the output lengths, and
$L=L_{\mathrm{in}}+L_{\mathrm{out}}\le2n^2$. Cardinalities of excluded sets may be much
larger in aggregate, but they are not part of this budget and are never
enumerated. Reading the records costs $O(\II)$. Updating a ball is a linear
merge of its old interval list and its new shell, whose sizes are already
charged to $\II$ as an excluded set and an output; maintaining cardinalities and testing
completion also cost $O(\II)$. The remaining work, namely the boundary
computations, the scans, the restricted orders and the stabbing path, takes
$\Os(n^2/\Delta+n^{5/4})$ time.

\emph{Expected bounds and exact answers.}
Every order yields exact sets and eccentricities; the random order affects
only the sizes of their representations. The stabbing-path guarantee fails
with probability at most $n^{-1}$. If the construction exceeds its $\Os(n^{5/4})$ time
bound, stop it and use an arbitrary order; this adds only to the
failure event and keeps the answers correct. For any order,
$H\le mn=O(\Delta n^2)$, so the failure event contributes $O(\Delta n)$ to
$E[H]$. By \eqref{eq:H} and \eqref{eq:Nbound}, $E[\II]=\Os(\Delta n^{7/4})$,
while the length bound holds deterministically. Since
$n^{5/4}\le\Delta n^{7/4}$, the reduction, including the $O(\II)$
bookkeeping, takes expected time $\Os(n^2/\Delta+\Delta n^{7/4})$.
\end{proof}

\begin{proof}[Proof of \cref{lem:growth-step}]
We first take $W=V(G)$. In a disk graph, $N[s]$ consists of $s$ and its neighbours. For the first
identity, if $t\in N[s]$ and $x\in\Nb{r}{t}$, then $d_G(s,x)\le d_G(s,t)+r\le
r+1$. Conversely, let $d_G(s,x)\le r+1$. If $d_G(s,x)\le r$, then
$x\in\Nb{r}{s}$ and $s\in N[s]$. Otherwise a shortest $s$--$x$ path has a second
vertex $t\in N[s]$ with $d_G(t,x)=r$.

For the second identity, let $x\in\Sh{r+1}{s}$. The second vertex $t$ of a
shortest $s$--$x$ path satisfies $d_G(t,x)=r$, so $x\in\Sh{r}{t}$, and
$x\notin\Nb{r}{s}$. Conversely, if $x\in\Sh{r}{t}$ for some $t\in N[s]$ and
$x\notin\Nb{r}{s}$, then $r<d_G(s,x)\le d_G(s,t)+r\le r+1$.
For a general set $W$, intersect both identities with $W$: intersection with a
fixed set distributes over unions, and $(A\setminus B)\cap W=(A\cap
 W)\setminus(B\cap W)$ for all sets $A$ and $B$.
\end{proof}

\begin{proof}[Proof of \cref{cor:growth-is}]
The disks intersecting $D_s$ are those of $N[s]$. Since $s$ is not a
boundary vertex of $P$, they all belong to $P$, so the union $U_{D_s}$ is the
union of the modified shells $\Sh{r_P}{t}_P$ over $t\in N[s]$, and by
\cref{lem:growth-step} with $W=R_P$ and $r=r_P$, removing the excluded set leaves exactly
$\Sh{r_P+1}{s}_P$. A query of one piece intersects no input disk of another piece,
so the positions of different pieces may share the universe $[1,n]$, and the
queries of all pieces form one instance. No interval
representation of $U_{D_s}$ is constructed.
\end{proof}

\begin{proof}[Proof of \cref{fact:masked}]
Fix one query and write $U=U_Q$ and $C=C_Q$. The excluded set is given by its sorted
maximal intervals. Enumerate the at most $\mathrm{runs}(C)+1$ maximal
intervals $J=[l,z]$ of $[1,u]\setminus C$. In each $J$, maintain a suffix
$[x,z]$, initially with $x=l$, and repeat the following steps.
\begin{enumerate}
\item If $x>z$, or avoidance reports $U\cap[x,z]=\emptyset$, finish $J$.
  Otherwise find the first covered position $a$ of $[x,z]$ by binary search:
  maintain an interval known to contain a covered position, test its left half
  for avoidance, and keep the right half if the left half is avoided and the
  left half otherwise.
\item Starting from the covered singleton $[a,a]$, test whether
  $[a,\min\{z,a+2^j-1\}]\subseteq U$ for $j=1,2,\dots$. If a successful test
  reaches $z$, the run ends at $z$. At the first failure, binary search between
  the last successful endpoint and the failed one for the least $t$ such that
  $[a,t]\not\subseteq U$; the run ends at $y=t-1$.
\item Report the run $[a,y]$, set $x=y+1$, and repeat.
\end{enumerate}
The first step skips exactly the uncovered positions before the next run. In
the second step the predicate $[a,t]\subseteq U$ is monotone in $t$, and its
last true endpoint is the end of the run within $J$. Thus each reported
interval is a maximal interval of $U\cap J$, and every covered position of $J$
is reported. Distinct intervals $J$ are separated by positions of the excluded set, so the
concatenated output is exactly the maximal interval representation of
$U\setminus C$.

Consider a reported run of length $\ell\ge1$. Each successful doubling test has
length at most $\ell$; if a doubling test fails, its predecessor had length less
than $\ell+1$, so the failed test has length at most $2\ell$, and truncation at
$z$ only shortens it. Every binary-search test is a prefix of the failed
interval. Hence each cover query for this run has length at most $2\ell$, and
there are $O(\log u)$ of them. Summing over the $K$ reported runs gives
$O(K\log u)$ cover queries of total length $O(L_{\mathrm{out}}\log u)$.
Each query makes at most one final avoidance test per interval $J$ and
$O(\log u)$ avoidance tests per reported run; over all queries there are at
most $q+M$ intervals $J$, so there are $O((q+M+K)\log u)$ avoidance tests.
Enumerating complements, maintaining endpoints and writing the answers takes
$O(q+M+K)$ time, and the searches spend constant time per query, so
the further time is $O((q+M+K)\log u)$. In particular, an empty answer needs no cover query,
and no bound involves the cardinality of an excluded set or the length of a skipped gap.
\end{proof}

\begin{proof}[Proof of \cref{lem:block-rainbow}]
If $Q$ intersects a disk fully covering $B$, every position of $B$ is covered. If
$Q$ intersects a copy of colour $j$ for every $j$, the original disk of that copy
intersects $Q$ and its interval contains $j$. Conversely, suppose $B$ is covered and
no disk fully covering $B$ intersects $Q$. Then each $j\in B$ lies in $I_D$ for
some $D$ intersecting $Q$, and this $D$ does not fully cover $B$, so it partially
covers $B$ and has a copy of colour $j$, which intersects $Q$.
\end{proof}

\section{Proof of the decomposition lemma}
\label{app:ldd}

The proof uses the following fact about connectivity.

\begin{fact}[Components of a disk graph]
\label{fact:union}
The connected components of a disk graph are in one-to-one correspondence
with the connected components of the union of its closed disks. For $m$
disks, the union has complexity $O(m)$ and can be computed, together with the
assignment of every disk to its union component, in $O(m\log m)$ time, for
example via the power diagram~\cite{Aur87}.
\end{fact}

Disks contained in other disks belong to the component of any disk containing
them, and tangencies are handled by exact contact predicates.

\begin{proof}[Proof of \cref{lem:ldd}]
Set $\phi=\frac{24}{\Delta}\log n$ and $s=1/\phi=\Delta/(24\log n)$, where $\log$ is to
base~$2$; note $\phi<1$.

\emph{Algorithm.}
We maintain a collection of connected residual subgraphs, initially $\{G\}$.
Each residual subgraph $C$ processed by the algorithm is a \emph{recursion
node}. If $|C|<s$, mark $C$ as \emph{terminal}; it will later be attached to its
parent's basic piece.
Otherwise choose a vertex $v\in C$, compute $d_C(v,\cdot)$ by
\cref{fact:sssp}, and write $N_j=\Nb{j}{v}_C$ for the ball of radius $j$ about $v$ in $C$. Let $\ell\ge2$
be the least integer with
\begin{equation}
\label{eq:growth}
  |N_\ell|\le(1+\phi)|N_{\ell-2}| .
\end{equation}
Such an $\ell$ exists, since balls stabilise at $C$. We call
$Z=N_\ell\setminus N_{\ell-2}$ the two \emph{stopping layers}; as
$N_{\ell-2}\subseteq N_\ell$, \eqref{eq:growth} says that
$|Z|\le\phi|N_{\ell-2}|$. Remove the \emph{basic
piece} $P=N_{\ell-1}$, compute the components of $C\setminus P$ by
\cref{fact:union}, and process each as a new recursion node.
\Cref{fig:ldd} illustrates one step.

\emph{Diameter of a basic piece.}
For every even $\ell'$ with $2\le\ell'\le\ell-1$, \eqref{eq:growth} fails, so
$|N_{\ell'}|>(1+\phi)|N_{\ell'-2}|$. Let
$k=\lfloor(\ell-1)/2\rfloor$. Chaining these inequalities gives
$n\ge|N_{2k}|\ge(1+\phi)^k$, with equality possible only for $k=0$. Since $\ln(1+x)\ge x\ln 2$ for $0\le x\le1$,
\[
  k\le\frac{\ln n}{\ln(1+\phi)}\le\frac{\ln n}{\phi\ln2}=\frac{\log n}{\phi}
  =\frac{\Delta}{24}.
\]
Hence $\ell-1\le2k+1\le\Delta/12+1$. Every vertex of $P$ is joined to $v$ by a
shortest path in $C$, all of whose vertices lie in $P$, so
$\diam(G[P])\le2(\ell-1)\le\Delta/6+2$.

\emph{Size of a basic piece.}
If $P\ne C$, then $C$ is connected, so some vertex of $C\setminus P$ is
adjacent to $P$ and lies in $N_\ell\setminus N_{\ell-1}\subseteq Z$. Hence
$1\le|Z|\le\phi|N_{\ell-2}|$, and $|P|\ge|N_{\ell-2}|\ge1/\phi=s$. If $P=C$, then
$|P|=|C|\ge s$ because $C$ is not terminal. Thus every basic piece has at least
$s$ vertices.

\emph{Boundary.}
Consider an edge $xy$ of $G$ whose endpoints end up in different basic or
terminal pieces. Let $C$ be the last recursion node containing both $x$ and $y$;
the node $C$ is not terminal, and its basic piece $P$ contains exactly one of
them, say $x$: both cannot lie in $P$, and if neither did, the edge $xy$ would
put them in the same component of $C\setminus P$, a later recursion node
containing both. Distances from $v$ differ by at most one across an edge, so $x\in N_{\ell-1}\setminus N_{\ell-2}$ and
$y\in N_\ell\setminus N_{\ell-1}$. So every vertex that has a
neighbour in another piece lies in the stopping layers $Z$ of some non-terminal recursion node.
These have at most $\phi|N_{\ell-2}|\le\phi|P|$
vertices. The basic pieces are disjoint, so the total number of boundary
vertices is at most $\phi n=O(\frac{n}{\Delta}\log n)$. The merging step below does not
create new boundary vertices.

\emph{Merging terminal components.}
Since $\Delta\le n$, we have $s<n$, so the root $G$
is not terminal. Hence every terminal node $T$ is a component of $C\setminus
P$ for its parent node $C$ with basic piece $P$. As $C$ is connected, $T$ has
a neighbour in $P$; attach $T$ to $P$. A final piece then consists of one
basic piece $P$ and the terminal components attached to it, each adjacent to
$P$. It induces a connected subgraph and has at least $s$ vertices. A vertex of an attached component $T$ reaches $P$, through
$G[T]$ and one attachment edge, in at most $(|T|-1)+1=|T|<s$ steps. Hence the
final piece $P^+$ satisfies
$\diam(G[P^+])<\diam(G[P])+2s\le\Delta/6+2+\Delta/12<\Delta$, using
$s\le\Delta/24$ and $\Delta>24$; for two vertices of the same attached
component, the route through $P$ is an upper bound.

\emph{Boundary sets.} By the boundary argument above, every vertex with a
neighbour in another final piece lies in the stopping layers $Z$ of a
non-terminal node. These layers are known from the distance computations and have at most $\phi n$
vertices in total. For each such candidate $x$, scan all disks and test
whether $D_x$ intersects a disk of another final piece. This takes $O(n)$ time per
candidate, $O(\phi n^2)=O(\frac{n^2}{\Delta}\log n)$ in total, and gives the exact
sets $\partial P_i$.

\emph{Running time.}
One recursion node $C$ costs $O(|C|\log|C|)$ for the shortest-path computation
and the components. Charge this cost to the disks of $C$. Along the chain of
recursion nodes containing a fixed disk, every node except possibly the last
removes a basic piece of at least $s$ vertices, and these pieces
are disjoint. So each disk lies in at most $n/s+1$ recursion nodes, and
\[
  \sum_{C}|C| \le n\Bigl(\frac{n}{s}+1\Bigr) = O\Bigl(\frac{n^2\log n}{\Delta}\Bigr),
\]
giving total time $O(\frac{n^2}{\Delta}\log^2 n)$ for the recursion. Recording the parent basic
piece of each terminal component takes constant time, final piece labels are
assigned in one linear pass, and the boundary sets take $O(\frac{n^2}{\Delta}\log n)$ time, so the total remains
$O(\frac{n^2}{\Delta}\log^2 n)$.
\end{proof}

\section{Proofs for the farthest-colour subdivision}
\label{app:rainbow}

\begin{lemma}[Triple points are finite]
\label{lem:triple-finite}
If no two of three disks are internally tangent or equal, then the set of
points with equal signed distance to all three disks is finite.
\end{lemma}

\begin{proof}
Let $q$ be such a point. The point $q$ is not a centre of the three disks. If
$q=p_i$, then $\delta_j(p_i)=\delta_i(p_i)=-r_i$ for another disk $j$, that is,
$\|p_i-p_j\|=r_j-r_i$, so the two disks are internally tangent or equal. Hence
$\delta_1,\delta_2,\delta_3$ are smooth near $q$, with unit gradients
$u_i=(q-p_i)/\|q-p_i\|$. These gradients are pairwise distinct. If $u_i=u_j$,
then $p_i$ and $p_j$ lie on a common ray from $q$, so
$\bigl|\|q-p_i\|-\|q-p_j\|\bigr|=\|p_i-p_j\|$; since $\delta_i(q)=\delta_j(q)$
gives $\|q-p_i\|-\|q-p_j\|=r_i-r_j$, this means $\|p_i-p_j\|=|r_i-r_j|$, which
is excluded. Three distinct points of the unit circle are not collinear, so
$u_1-u_2$ and $u_1-u_3$ are linearly independent, and the map
$(\delta_1-\delta_2,\delta_1-\delta_3)$ has a nonsingular derivative at $q$.
By the inverse function theorem, $q$ is an isolated zero of this map. The set
of all such points is semialgebraic, and a semialgebraic set all of whose
points are isolated has finitely many connected components and is therefore
finite~\cite[Section~2.4]{BCR98}.
\end{proof}
\begin{proof}[Proof of \cref{lem:triple}]
Write $S=S_a\cup S_b\cup S_c$, and let the region of a disk $i\in S$ be the
open set of points $x$ with $\delta_i(x)<\delta_j(x)$ for every other
$j\in S$. A point lies on an edge of $\Apo(S)$ if it is in the closure of
exactly two regions, and it is a vertex if it is in the closure of at least
three.

Suppose $f_a(q)=f_b(q)=f_c(q)=\varphi$, and for $x\in\{a,b,c\}$ let $i_x\in S_x$
attain $f_x(q)$. No fourth disk of $S$ has signed distance $\varphi$ at $q$,
since otherwise four disks would have equal signed distance at $q$. Hence the
disks $i_a,i_b,i_c$ are unique, every other disk of $S$ has signed distance
greater than $\varphi$ at $q$, and by continuity this remains true, with
$\varphi$ replaced by $\min\{\delta_{i_a},\delta_{i_b},\delta_{i_c}\}$, in a
neighbourhood $V$ of $q$.

As in the proof of \cref{lem:triple-finite}, $q$ is not a centre of these
three disks, so $\delta_{i_a},\delta_{i_b},\delta_{i_c}$ are smooth near $q$,
and their unit gradients $u_i=(q-p_i)/\|q-p_i\|$ are pairwise distinct.

Fix one of the three disks $i$ and set $h_i=-u_i$. For each other disk $j$
of the three, $u_j\ne u_i$ are unit vectors, so $u_j\cdot u_i<1$ and
$u_i\cdot h_i=-1<-u_j\cdot u_i=u_j\cdot h_i$. Since $\delta_i(q)=\delta_j(q)$,
the first-order expansions at $q$ give
$\delta_i(q+th_i)-\delta_j(q+th_i)=-t(1-u_i\cdot u_j)+o(t)<0$ for all
sufficiently small $t>0$. For such $t$ the point $q+th_i$ also lies in $V$, where
every other disk of $S$ is farther, so $i$ is the unique nearest disk there and
$q+th_i$ lies in the region of $i$. Hence $q$ is in the closure of the
regions of $i_a$, $i_b$ and $i_c$, and it is a vertex of $\Apo(S)$ incident to
regions of all three colours.

Conversely, at a vertex incident to regions of disks of colours $a,b,c$, these
three disks have equal signed distance, by continuity, and no other disk of
$S$ is nearer. Each is then nearest within its own colour, so
$f_a(q)=f_b(q)=f_c(q)$.
\end{proof}

\begin{proof}[Proof of \cref{lem:subdivision}]
\emph{Kept arcs form a planar subdivision.}
We do not form the arrangement of all equality graphs. Two kept arcs from
different equality graphs can meet only at a point where all their incident
colours attain $F$. If the two graphs share a colour, the meeting point has
three equal colour minima and is one of the triple points, hence an
endpoint of both arcs. If they share no colour, four colour minima coincide,
which general position excludes. Thus kept arcs meet only at common endpoints and form a planar subdivision.

\emph{Kept arcs suffice.}

Let $\Gamma$ be the union of the kept arcs and their endpoints. Consider a
connected component $\Phi$ of $\R^2\setminus\Gamma$; we show that one colour
attains $F$ throughout $\Phi$. Let $U$ be the set of points that lie on no
equality graph; at a point of $U$ exactly one colour attains $F$. Each equality
graph $E_{ab}$ consists of edges and vertices of $\Apo(S_a\cup S_b)$, so $U$
is open and dense. Let $q,q'\in\Phi\cap U$, with farthest colours $a$ and
$a'$, and suppose $a\ne a'$. Join $q$ to $q'$ by a path in $\Phi$ that avoids
the finitely many vertices of the equality graphs and triple points; this is
possible because $\Phi$ is open and connected. The set of points of the path
at which $a$ attains $F$ is closed, contains $q$ and misses $q'$; let $p$ be
a boundary point of it. Then $a$ attains $F$ at $p$, and, as there are
finitely many colours, so does some colour $d\ne a$ that attains $F$ at points
of the path arbitrarily close to $p$. Hence $p\in E_{ad}$ with
$f_a(p)=f_d(p)=F(p)$. The point $p$ lies in the relative interior of an
elementary arc of $E_{ad}$, which by \cref{lem:arc-constant} satisfies
$f_a=f_d=F$ throughout and is therefore kept. Hence $p\in\Gamma$,
contradicting $p\in\Phi$. So all points of $\Phi\cap U$ have the same
farthest colour $a$. As $\Phi\cap U$ is dense in $\Phi$ and $f_a-F$ is
continuous, $f_a=F$ throughout $\Phi$. Conversely, every kept arc has $f_a=f_b=F$ in its interior,
so it is a tie edge, and it separates two
different faces with different labels, as shown under \emph{Time} below.

\emph{Complexity.}
The equality graphs have $O(Xg)$ features in total, including their unbounded
ends and vertex-free components. Splitting them at the $O(Xg^2)$ triple points
gives $O(Xg^2)$ vertices and arcs, and Euler's formula bounds the number of
faces by $O(Xg^2)$.

\emph{Time.}
The triple diagrams have total input size $O(Xg^2)$, and the pair and
colour diagrams are smaller, so constructing them takes $\Ot(Xg^2)$
time. Assigning triple points, sorting breakpoints along arcs, and assembling the
subdivision take $\Ot(Xg^2)$ time. Testing the $O(Xg^2)$ arcs in step~2
takes $\Ot(Xg^3)$ time, which dominates. Each face is labelled in $O(1)$ time from an incident kept arc, as in step~3; this is correct because, near the relative interior of a kept arc $\gamma\subseteq E_{ab}$, every third colour is strictly nearer than $a$ and $b$, so the farthest colour on each side is the farther of $a$ and $b$, and by the first part of the proof it is the farthest colour on the whole incident face. The two sides get different labels: $\gamma$ lies on an edge of $\Apo(S_a\cup S_b)$ between a disk $i\in S_a$ and a disk $j\in S_b$, and near $\gamma$ the unique nearest disk of $S_a\cup S_b$ is $i$ on one side and $j$ on the other, so $f_a<f_b$ on one side and $f_b<f_a$ on the other. The two faces are distinct, since otherwise $a$ would attain $F$ throughout a face containing points with $f_a<f_b$. Point location on the subdivision is built in $\Ot(Xg^2)$ time. If no arc is kept, a single evaluation of $F$ labels the whole plane.
\end{proof}

\section{Degenerate inputs of the rainbow structure}
\label{app:degenerate}

This appendix completes \cref{sec:rainbow} for inputs that are not in general
position.
To answer a rainbow query with a disk $Q$ of centre $q$ and radius $R$, it suffices to find a colour $c$ and a disk $D_i\in S_c$ with $\delta_i(q)=f_c(q)=F(q)$ in the original input: by \eqref{eq:intersect} and \eqref{eq:rainbow-F}, the comparison $\delta_i(q)\le R$ then answers the query exactly, including when $Q$ and $D_i$ are tangent. We resolve ties during construction and point location by a symbolic perturbation, and show at the end of this appendix that the colour and disk returned by the two point locations satisfy these equalities for the original input.

The following remark explains why the perturbation is necessary.

\begin{remark}[Coinciding copies]
\label{rem:coinciding}
In the block reduction of \cref{lem:block-rainbow}, a disk whose interval
contains several positions of a block has one copy for each of them, all with
the same centre and radius. Two colour functions can then agree on a region of
positive area. In \cref{fig:ex-rainbow}, $D_9$ is the nearest disk of both
colours $7$ and $8$ throughout the hatched region of $B_3$, and $D_{11}$ is
the nearest disk of both colours $10$ and $12$ throughout that of $B_4$. The
equality graph of such a pair of colours is not a curve, so general position
fails. Such degeneracies arise naturally in the block reduction, rather than
only in exceptional inputs. The perturbation described below resolves this: copies of
one disk in different colours are perturbed independently, so they become
distinct disks, and the perturbed instance is in general position
(\cref{lem:perturbed}).
\end{remark}

First remove repeated disks within each colour; this changes no function
$f_c$. The remaining degeneracies, including those of \cref{rem:coinciding},
are removed by an explicit symbolic perturbation in the style of simulation of
simplicity~\cite{EM90}. Collect the centre coordinates and radii of all copies
in a vector $x_0\in\R^{3X}$, so that different copies, including copies of one
disk, occupy different coordinates, and number the coordinates
$1,\dots,3X$. Let $N$ be a constant larger than the total degree of every
polynomial used below, and for $\varepsilon>0$ set
\[
  x(\varepsilon)_j=x_{0,j}+\varepsilon^{N^j}\qquad(1\le j\le 3X).
\]
We write $\delta^\varepsilon_i$, $f^\varepsilon_c$, $F^\varepsilon$ and
$\Apo^\varepsilon$ for the perturbed functions and diagrams. The perturbation
only increases coordinates, so radii stay nonnegative.

For a polynomial $P$, write $P(x_0+y)=\sum_\beta c_\beta y^\beta$.
Substituting $y_j=\varepsilon^{N^j}$ turns $y^\beta$ into
$\varepsilon^{\sum_j\beta_jN^j}$, and since every $\beta_j<N$, distinct
monomials receive distinct exponents. Hence $P(x(\varepsilon))$ is
identically zero as a polynomial in $\varepsilon$ only if $P(x_0+y)$ is the
zero polynomial, that is, only if $P$ is. Otherwise, for all sufficiently small
$\varepsilon>0$, its sign is the sign of the nonzero coefficient $c_\beta$
with the smallest exponent. We call this sign, or $0$ if $P(x(\varepsilon))$
vanishes identically, the \emph{symbolic sign} of $P$. We work in the real
RAM, with exact arithmetic on the coordinates of $x_0$. If $P$ has constant
degree and involves constantly many coordinates, then $P(x_0+y)$ has
constantly many monomials, and its symbolic sign is computed in $O(1)$ time
by expanding it in those coordinates. The exponents
$\sum_j\beta_jN^j$ are never computed: they are represented by their
multi-indices $\beta$, and since every $\beta_j<N$, two exponents compare as
the multi-indices do at the largest coordinate index where they differ. No
numerical value of $\varepsilon$ is ever needed.

\begin{lemma}[Perturbed instance]
\label{lem:perturbed}
There is $\varepsilon_0>0$ such that for every $\varepsilon\in(0,\varepsilon_0)$:
\begin{enumerate}
\item[(a)] the perturbed instance is in general position in the sense of
  \cref{sec:rainbow};
\item[(b)] every predicate evaluated while constructing the structure of
  \cref{thm:rainbow} has the sign given by its symbolic evaluation.
\end{enumerate}
\end{lemma}

\begin{proof}
(a) Describe $k$ disks by their parameter vector
$x=(p_1,r_1,\dots,p_k,r_k)\in\R^{3k}$. Two disks are internally tangent or
equal exactly when their parameters lie in the zero set of the nonzero
polynomial $P_2(x)=\|p_1-p_2\|^2-(r_1-r_2)^2$ on $\R^6$. Let
$Z_4\subseteq\R^{12}$ be the set of parameter vectors of four disks for which
some point has equal signed distance to all four. It is the image of
$\R^2\times\R\times(\R^2)^4$ under the semialgebraic map
$(q,\sigma,p_1,\dots,p_4)\mapsto(p_1,\|q-p_1\|-\sigma,\dots,p_4,\|q-p_4\|-\sigma)$,
so $Z_4$ is semialgebraic of dimension at most $11$~\cite[Section~2.8]{BCR98},
and there is a nonzero polynomial $P_4$ on $\R^{12}$ that vanishes on $Z_4$.
For a pair or a quadruple of copies, including copies of one disk, the
polynomial $P_2$ or $P_4$ applied to their coordinates is a nonzero polynomial
in the coordinates of $x_0$, so by the property above it is not identically
zero after substituting $x(\varepsilon)$ and has finitely many roots in
$\varepsilon$. There are finitely many pairs and quadruples, so for all
sufficiently small $\varepsilon>0$ no two copies are internally tangent or
equal and no four copies have a common point of equal signed distance. This is
general position.

(b) The construction evaluates finitely many predicates. Each is a Boolean combination of signs of polynomials of constant degree in the coordinates of constantly many copies, because every object it handles is defined by constantly many disks:
\begin{itemize}
\item Every vertex of a colour, pair or triple diagram, and every triple point, is a point with equal signed distance to three disks, so its coordinates are roots of a polynomial system of constant degree in the coordinates of these disks. The square roots in the Apollonius predicates are removed by squaring with the accompanying sign conditions.
\item Every edge of these diagrams, and hence every elementary arc $\gamma$, lies on the bisector of two disks $i$ and $j$, which is a branch of a hyperbola, or a line if $r_i=r_j$. We choose $q_\gamma$ explicitly. If $\gamma$ has two endpoints $u$ and $v$, then $q_\gamma$ is the point where $\gamma$ meets the perpendicular bisector of the segment $uv$; it is unique and lies in the relative interior of $\gamma$, because the branch is convex. If $\gamma$ has one endpoint $u$, then $q_\gamma$ is the first point of $\gamma$, starting from $u$, at distance $1$ from $u$. If $\gamma$ has no endpoint, then $q_\gamma$ is the apex of the hyperbola branch, or any fixed point of the line. In each case $q_\gamma$ is defined by at most eight disks.
\item Faces are labelled without sample points (step~3 of \cref{sec:assemble}): which side of a kept arc $\gamma$ has $\delta_i>\delta_j$ is decided by a predicate in $i$, $j$ and $q_\gamma$.
\item For point location, every arc is further split at its points of vertical tangency, which depend on its two disks, so that the point-location structure compares points only with $x$-monotone arcs whose endpoints are defined by constantly many disks.
\end{itemize}
 After substituting
$x(\varepsilon)$, each of these polynomials is either identically zero or has
finitely many roots, so its sign is constant on an interval
$(0,\varepsilon_P)$ and equals its symbolic sign. Let $\varepsilon_0$ be the
minimum of these $\varepsilon_P$ and of the bound from~(a).
\end{proof}

By \cref{lem:perturbed}(a),
\cref{lem:triple-finite,lem:triple,lem:arc-constant,lem:subdivision} apply
verbatim to the perturbed instance. Its colour classes have the same sizes
$n_c$ as the input after the removal of repeated disks, so the bounds of
\cref{fact:apo}, \eqref{eq:counts} and
\cref{thm:rainbow} hold unchanged. By \cref{lem:perturbed}(b), the structure
built is the same for all $\varepsilon\in(0,\varepsilon_0)$, and the algorithm
computes it by evaluating every predicate through symbolic signs, in $O(1)$
time per predicate.

\emph{Queries.} Answer a query as in \cref{thm:rainbow}, but evaluate the two
point locations through symbolic signs, with the query centre
unperturbed, and make the final comparison
$\delta_i(q)\le R$ with the unperturbed function. If a boundary test of a point
location has symbolic sign $0$, then $q$ lies on a perturbed edge or vertex
for all small $\varepsilon$, and any incident face or disk region may be used,
as in \cref{sec:rainbow-queries}; other predicates with symbolic sign $0$
follow their usual convention for equality. This is still correct. Fix
the query centre $q$. Each predicate along the search has constant sign for
all sufficiently small $\varepsilon$, so the returned colour $c$ attains
$F^\varepsilon(q)$ and the returned disk $i$ of colour $c$ attains
$f^\varepsilon_c(q)$ for all sufficiently small $\varepsilon>0$. As
$\varepsilon\to0^+$, each $\delta^\varepsilon_j(q)$ converges to $\delta_j(q)$,
and hence each $f^\varepsilon_{c'}(q)$ converges to $f_{c'}(q)$. If
$f_c(q)<F(q)=f_{c'}(q)$ for some colour $c'$, then
$f^\varepsilon_c(q)<f^\varepsilon_{c'}(q)$ for all sufficiently small
$\varepsilon$, which contradicts the choice of~$c$. Hence $f_c(q)=F(q)$, and
by the same argument within colour $c$, $\delta_i(q)=f_c(q)=F(q)$. By
\eqref{eq:intersect}, the test $\delta_i(q)\le R$ therefore decides the
rainbow query exactly, including the closed-disk convention.

\begin{proof}[Proof of \cref{thm:rainbow}]
The structure is the farthest-colour subdivision of
\cref{lem:subdivision} with its point-location structure, together with the
colour diagrams and their point-location structures.  By
\cref{lem:subdivision} and \cref{fact:apo}, it is built in $\Ot(Xg^3)$ time,
and it occupies $O(Xg^2)$ space for the subdivision and $O(X)$ for the
colour diagrams. 
A query with centre $q$ and radius $R$ locates $q$ in the subdivision, obtaining a colour $c$ with $f_c(q)=F(q)$; if $q$ lies on an edge or a vertex, the label of any incident face will do, since $f_c=F$ on that face and hence at $q$ by continuity. It then locates $q$ in the colour diagram of $c$, obtaining a disk $D_i$ with $\delta_i(q)=f_c(q)=F(q)$ (any disk whose region has $q$ in its closure will do), and answers by the comparison $\delta_i(q)\le R$. This is correct by \eqref{eq:rainbow-F}. Since $g\le X$, both point locations take $O(\log X)$ time. For arbitrary inputs, the construction and the queries above are carried out under the symbolic perturbation, with the same bounds.
\end{proof}

\section{Proof of \cref{lem:link3}}
\label{app:grouped}

All intervals in this appendix are nonempty integer intervals in $[1,u]$;
empty input lists are allowed. Let $p$ count the input-disk records and their
interval records, and let $L_{\mathrm{in}}$ be the total length of the input
intervals. All logarithms in the bounds have arguments at least two. The
structures below use the input disks only through intersection and rainbow
structures (\cref{lem:link3}), built on fixed sets of disks and copies, and
add no general-position assumption. If $p=0$, every answer is empty and each
query takes constant time, so the lemmas below assume $p\ge1$.

\begin{lemma}[Static online interval cover]
\label{lem:online-cover}
For $1\le b\le u$, the input can be preprocessed, with intersection structures
for sets of total size $O(pb+L_{\mathrm{in}}/b)$, rainbow structures for sets
$X_B$ of at most $b$ colours with $\sum_B|X_B|\le 2pb$, and
$\Ot(pb+L_{\mathrm{in}}/b)$ further time, so that any subsequent query $(Q,J)$
decides whether $J\subseteq U_Q$ with $O(b+|J|/b)$ queries to these
structures and $\Ot(b+|J|/b)$ further time. The queries need not be known
during preprocessing.
\end{lemma}

\begin{proof}
We follow the block reduction of~\cite[Lemma~2.14 and Appendix~C.1]{CCGKLZ25},
changing only the treatment of position colours. Split $[1,u]$ into blocks of
$b$ consecutive positions, with a possibly shorter last block. For a block
$B$, an input interval either fully covers $B$ or partially covers it, and an
interval partially covers at most two blocks.

\emph{Disks partially covering a block.} Give each position of a block its own
colour and create the copies of \cref{lem:block-rainbow}. An interval
contributes at most $b$ copies to each of the at most two blocks it partially
covers, so there are at most $2pb$ copies in total. Build a rainbow structure
for the copies $X_B$ of each block, with its at most $b$ colours, and an
intersection structure for the copies of each single position. A block with a
missing colour answers rainbow queries negatively. Only blocks with copies are
stored; absent blocks are detected by dictionary lookup.

\emph{Disks fully covering a block.} For every input
interval record $I$, enumerate the blocks contained in $I$ and append the
disk of the record to a list $A_B$ for each such block $B$. An interval of
length $\ell$ contains at most $1+\ell/b$ blocks, the extra one accounting
for a shorter last block, so this takes $O(p+L_{\mathrm{in}}/b)$ time and the
lists have total size $O(p+L_{\mathrm{in}}/b)$. Build an intersection
structure for each nonempty list, and store the nonempty lists in a
dictionary keyed by block; an absent block has an empty list. Repeated disks
are harmless and may be removed from a list.

\emph{Queries.} For a complete query block $B$, first ask whether $Q$ intersects a
disk of $A_B$. If it does, $B$ is covered; otherwise all coverage comes from
partial records, and by \cref{lem:block-rainbow} the block is covered exactly
when the rainbow query for $B$ is positive. For each of the at most two
incomplete query blocks, use the same whole-block test and, if it fails, test
each requested position $j$ with the intersection structure of the copies of
colour $j$; a position is covered exactly when $Q$ intersects a disk fully covering
the block or a disk partially covering it whose interval contains $j$. There
are at most $2b$ such positions. A query interval $J$ meets at most $|J|/b+1$
complete blocks, so a query asks $O(b+|J|/b)$ structure queries and spends
$\Ot(b+|J|/b)$ further time on lookups. All structures are static, so the
argument applies to adaptively chosen queries as well.
\end{proof}

\begin{lemma}[Static interval avoidance]
\label{lem:avoid}
The input can be preprocessed, with intersection structures for sets of total
size $O(p\log^2 p)$ and $\Ot(p)$ further time, so that a query $(Q,[a,z])$
decides whether $U_Q\cap[a,z]=\emptyset$ with $O(\log^2 p)$ queries to
these structures and $\Ot(1)$ further time.
\end{lemma}

\begin{proof}
For each interval record $[l,r]$ store the point $(l,r)$ with its disk. The
record meets $[a,z]$ exactly when $l\le z$ and $r\ge a$. A two-level balanced
range tree decomposes this orthogonal query into $O(\log^2 p)$ canonical
subsets, and each record lies in $O(\log^2 p)$ of them. Build an
intersection structure for the disks of every canonical subset. Asking these
structures for the canonical subsets of a query decides whether some input
record both meets $[a,z]$ and has a disk intersecting $Q$; negating the answer
decides avoidance. Empty subsets return immediately.
\end{proof}

\begin{proof}[Proof of \cref{lem:link3}]
Let $p$ count the input-disk records and their intervals, $q$ the query
records, $M$ the excluded intervals and $K$ the reported intervals, so that
$\Nsea=p+q+M+K$, and write $\Lsea=L_{\mathrm{in}}+L_{\mathrm{out}}$. Build the
structures of \cref{lem:online-cover,lem:avoid}. Their intersection
structures have total size $O(pb+L_{\mathrm{in}}/b+p\log^2 p)$, their
rainbow structures satisfy $\sum_B|X_B|\le2pb$, and building them takes
$\Ot(pb+L_{\mathrm{in}}/b)$ further time. Answer the queries by
\cref{fact:masked}. Its $O((q+M+K)\log u)$ avoidance queries each ask
$O(\log^2 p)$ structure queries. Its $O(K\log u)$ cover queries have
total length $O(L_{\mathrm{out}}\log u)$, so by \cref{lem:online-cover}
they ask $O\bigl((Kb+L_{\mathrm{out}}/b)\log u\bigr)$ structure queries.
Together with the $O((q+M+K)\log u)$ further time of \cref{fact:masked}, all counts
are $\Ot(\Nsea b+\Lsea/b)$ because $b\ge1$. The input is static within an
instance, while its queries and excluded sets may be chosen adaptively. All answers of
the structures are exact, so the reporting is exact too.
\end{proof}

\section{Proof of \cref{cor:grouped-search}}
\label{app:proof}

\begin{proof}[Proof of \cref{cor:grouped-search}]
Apply \cref{lem:link3}. By \cref{fact:apo} and \eqref{eq:intersect}, the
Apollonius diagram of $m$ disks is an intersection structure with
$O(m\log m)$ preprocessing and $O(\log m)$ query time, since a query disk with
centre $q$ and radius $R$ intersects one of the disks exactly when $\min_i\delta_i(q)\le R$. By \cref{thm:rainbow}, since each $X_B$ has at most $b$ colours and $\sum_B|X_B|=O(\Nsea b)$ (\cref{lem:link3}), the rainbow
structures take $\sum_B\Ot(|X_B|b^3)=\Ot(\Nsea b^4)$ preprocessing and
logarithmic query time. All other terms are $\Ot(\Nsea b+\Lsea/b)$.
\end{proof}

\end{document}